\documentclass[twocolumn,times]{aastex701}

\usepackage{subcaption}

\usepackage{hyperref}
\defcitealias{Duan2026}{D26}

\begin{document}
\title{JADES: Influence of Environmental Overdensity on Variations from the Star-Forming Main-Sequence between $1<z<8$}

\author[orcid=0009-0006-4365-2246]{Petra Mengistu}
\affiliation{Department of Astronomy \& Astrophysics, University of California Santa Cruz, 1156 High St, Santa Cruz, CA 95064}
\email[show]{pmengist@ucsc.edu}

\author[orcid=0000-0002-4271-0364]{Brant Robertson} 
\affiliation{Department of Astronomy \& Astrophysics, University of California Santa Cruz, 1156 High St, Santa Cruz, CA 95064}
\affiliation{Institute of Astronomy, University of Cambridge, Madingley Road, Cambridge CB3 0HA, UK}
\email[]{brant@ucsc.edu}

\author[0009-0009-8105-4564]{Qiao Duan}
\affiliation{Kavli Institute for Cosmology, University of Cambridge, Madingley Road, Cambridge, CB3 0HA, UK
}
\affiliation{
Cavendish Laboratory, University of Cambridge, 19 JJ Thomson Avenue, Cambridge, CB3 0HE, UK}
\email[]{qd231@cam.ac.uk}

\author[0000-0001-6301-3667]{Courtney Carreira}
\affiliation{Department of Astronomy \& Astrophysics, University of California Santa Cruz, 1156 High St, Santa Cruz, CA 95064}
\email[]{ccarreir@ucsc.edu}

\author[0000-0001-7658-9710]{Anavi Uppal}
\affiliation{Department of Astronomy \& Astrophysics, University of California Santa Cruz, 1156 High St, Santa Cruz, CA 95064}
\email[]{anuppal@ucsc.edu}

\author[0000-0001-8630-2031]{Dávid Puskás}
\affiliation{Steward Observatory, University of Arizona, 933 N. Cherry Avenue, Tucson, AZ 85721, USA}
\email[]{dpuskas@arizona.edu}
\author[0000-0002-9280-7594]{Benjamin D.\ Johnson}
\affiliation{Center for Astrophysics $|$ Harvard \& Smithsonian, 60 Garden St., Cambridge MA 02138 USA}
\email[]{benjamin.johnson@cfa.harvard.edu}

\author[0000-0002-8224-4505]{Sandro Tacchella}
\affiliation{Kavli Institute for Cosmology, University of Cambridge, Madingley Road, Cambridge, CB3 0HA, UK
}
\affiliation{
Cavendish Laboratory, University of Cambridge, 19 JJ Thomson Avenue, Cambridge, CB3 0HE, UK}\email[]{st578@cam.ac.uk}

\author[0000-0002-8651-9879]{Andrew J.\ Bunker}
\affiliation{Department of Physics, University of Oxford, Denys Wilkinson Building, Keble Road, Oxford OX1 3RH, UK}
\email[]{andy.bunker@physics.ox.ac.uk}

\author[0000-0003-4565-8239]{Kevin Hainline}
\affiliation{Steward Observatory, University of Arizona, 933 N. Cherry Avenue, Tucson, AZ 85721, USA}
\email[]{kevinhainline@arizona.edu}

\author[0000-0001-7673-2257]{Zhiyuan Ji}
\affiliation{Steward Observatory, University of Arizona, 933 N. Cherry Avenue, Tucson, AZ 85721, USA}
\email[]{zhiyuanji@arizona.edu}

\author[0000-0002-5104-8245]{Pierluigi Rinaldi}
\affiliation{Department of Astronomy, The University of Texas at Austin, Austin, TX 78712, USA}
\affiliation{Cosmic Frontier Center, The University of Texas at Austin, Austin, TX 78712, USA}
\email[]{prinaldi@utexas.edu}

\author[0000-0003-2919-7495]{Christina C.\ Williams}
\affiliation{NSF National Optical-Infrared Astronomy Research Laboratory, 950 North Cherry Avenue, Tucson, AZ 85719, USA}
\email[]{christina.williams@noirlab.edu}

\author[0000-0001-9262-9997]{Christopher N.\ A.\ Willmer}
\affiliation{Steward Observatory, University of Arizona, 933 N. Cherry Avenue, Tucson, AZ 85721, USA}
\email[]{cnaw@as.arizona.edu}

\author[0000-0002-1369-6452]{Callum Witten}
\affiliation{Kavli Institute for Cosmology, University of Cambridge, Madingley Road, Cambridge, CB3 0HA, UK
}
\affiliation{
Cavendish Laboratory, University of Cambridge, 19 JJ Thomson Avenue, Cambridge, CB3 0HE, UK}
\email[]{cw795@cam.ac.uk}

\author[0000-0002-8876-5248]{Zihao Wu}
\affiliation{Center for Astrophysics $|$ Harvard \& Smithsonian, 60 Garden St., Cambridge MA 02138 USA}
\email[]{zihao.wu@cfa.harvard.edu}

\begin{abstract}

We analyze the impact of local galaxy environment
on variations from the star-forming main-sequence (SFMS) between $1<z\le8$ using the JWST Advanced Deep Extragalactic Survey (JADES) Data Release 5 (DR5). With a sample of 72,646 galaxies across the GOODS-S and GOODS-N fields, we determine continuous measures of the local environmental density using projected distances to the fifth nearest-neighbor, identifying a population of 6,386 galaxies residing in overdense environments as those with local densities a factor of 4 greater than the mean cosmic density. We find that galaxies lying on the SFMS do not exhibit differences in their typical star-formation rates with local density. Below the SFMS, galaxies in overdensities at the highest stellar masses ($M_\star>10^{10} M_\odot$) and lowest redshifts ($1<z\le1.5$) in our sample show heightened signatures of suppressed star-formation than their field counterparts over the past $\sim 300$Myr of star-formation. We find moderate indications that these environmental influences persist out to $z\sim 5$, with galaxies lying below the SFMS exhibiting a significant ($p<0.05$) bias to high overdensity relative to the population forming the SFMS. Toward higher redshifts ($5<z\le8$), galaxies in overdensities and the field display similar star-formation histories. Together, these trends provide further evidence that the local environmental density can play an influential role in galaxy evolution.

\end{abstract}


\section{Introduction}  
 Over cosmic history, galaxies exhibit a correlation between their star-formation rate (SFR) and stellar mass,
 known as the star-forming main sequence \citep[SFMS; see e.g.][]{Noeske2007, Speagle2014, Salmon2015, Schreiber2015,Tasca2015, Santini2017, Popesso2023, Simmonds2025, McClymont2025}. 
 This scaling relation reflects a typical SFR for a galaxy of a given stellar mass, describing the predicted stellar mass build-up and growth.
 As galaxies evolve, they deviate from the SFMS toward quiescence \citep[see e.g.][]{Blanton2003, Kauffman2003, Baldry2004, Tacchella2016}. Galaxies evolve off the SFMS in varied and complex ways, but the evolution
 from the SFMS likely originates from two primary influences: internal processes \citep[see e.g.][]{Tacchella2020,Maeda2023, Lammers2023, Yamamoto2026} and external factors induced by their surrounding environment \citep[see e.g.][]{Fu2025, Puskas2026_mergers, Chandro2026, Ito2026, Baker2026, Doven2026, He2026}.

Galaxies in overdensities have been observed to host a larger fraction of early-type galaxies \citep{Dressler1980}, possibly indicating an earlier formation time and quenching period for galaxies in such environments. At $z<1$, this picture remains consistent across a broad range of observations, with galaxies in dense environments showing redder colors, higher masses, and lower star-formation rates \citep{Hogg2004, Cooper2006, Balogh2004, Kauffmann2004, Peng2010}, properties indicative of quiescence. The strength of these trends increases in the most extreme environments, with galaxies in clusters displaying uniformly lower SFRs at fixed stellar mass compared to the SFMS of field galaxies \citep[see e.g.,][]{ Poggianti2006,Trudeau2009, Cooke2016, Lee-Brown2017,Old2020, Andrews2025, Lim2025}.

In the more distant universe, the connection between galaxy environment and the SFMS appears less clear. Galaxies in high-density environments at early epochs are expected to exhibit enhanced star-formation (SF) activity, either because their SF started earlier or increased as a result of the environmental density \citep{Overzier2016}. However, the short-term variability and stochasticity in the star-formation histories (SFHs) at high-redshift \citep[see e.g.][]{McClymont2025, Simmonds2025} can obscure the influence of such potential environmental impacts on star-formation.

Consequently, a variety of environmental trends with star-formation have been observed at $z \sim 1$. Several observations find signatures of environmental quenching \citep[e.g.][]{Muzzin2012, Nantais2013, Nantais2017, Strazzullo2019, Lemaux2019}, while others find either a reversal of the low-redshift trend, such that galaxies in dense environments have slightly enhanced SFRs at fixed stellar mass than the field \citep[e.g.][]{Elbaz2007, Cooper2008, Alberts2014, Shimakawa2018}, or no trend between star-formation and local environment \citep[e.g.][]{Tran2017,Nantais2020}

More recently, deep infrared observations with the \emph{James Webb Space Telescope} (\emph{JWST}) 
have provided access to the rest-frame optical at high-redshift, revealing the environments and star-formation histories of galaxies in the early universe to present day. Investigations of the properties of galaxies in various overdensities as distant as $z\sim 11$  have shown hints of enhanced SFRs at fixed stellar mass, owing to increased gas accretion \citep{Helton2024, Morishita2025a, Wu2026} and galaxy-interactions/mergers \citep{Behroozi2019, Puskas2026_mergers} that can incite rapid and enhanced star-formation. 

These investigations have so far focused on individual overdensities; a holistic, homogeneous, and large-area analysis of galaxies across a broad range of overdensity and cosmic time would provide further insight
into the influence of environment on galaxy evolution. 
In this paper, we present an analysis of the impact of galaxy environmental overdensity on deviations from the SFMS over the redshift range $1<z\le8$ 
using the JWST Advanced Deep Extragalactic Survey Data Release 5 \citep[hereafter JADES DR5;][]{Johnson2026, Robertson2026}. We derive a continuous measure of local environment from the nearby-galaxy overdensity and leverage the Bayesian constraints on star-formation histories and stellar masses from SED modeling using \texttt{Prospector} provided by JADES DR5. We specifically address the following questions: (1) how does the nearby-galaxy overdensity impact deviations from the SFMS? (2) how do environmental influences evolve with redshift?

The rest of this paper is structured as follows. In Section \ref{sec:data}, we describe the datasets and criteria used to define our sample. Section \ref{sec:overdensity} details the measurement of environmental overdensity. We present our analysis of the deviations from the SFMS as a function of environment in Section \ref{sec:results}, discuss physical interpretations in Section \ref{sec:discussion}, and summarize our conclusions in Section \ref{sec:conclusions}.  
All magnitudes are reported in the AB system \citep{Oke_AB} and physical lengths are expressed in comoving space unless stated otherwise. We assume a standard flat $\Lambda$CDM cosmology with $H_0 = 67.7 \rm{\,km/Mpc/s}$, $\Omega_{\rm{M}} = 0.31$, and $\Omega_{\rm{\Lambda}} = 0.69$.  

\section{Data}
JADES DR5 multi-band imaging (comprising the JADES observations and ancillary data within its footprint) has detected $\sim$500,000 sources across the GOODS-S and GOODS-N legacy deep fields. The JADES NIRCam medium-depth observations cover 167 $\rm{arcmin}^2$ at eight \textit{JWST} wide bands (F070W, F090W, F115W, F150W, F200W, F277W, F356W, F444W) and two medium bands (F335M, F410M), reaching a point-source depth of $m_{F277W, AB} \le 29.1 \rm{\,mag}$ \citep{Rieke2023,Eisenstein2026}. The deep NIRCam observations cover 42 $\rm{arcmin}^2$ at all bands with medium-depth coverage, excluding F070W, and include three additional medium bands (F162M, F182M, F300M), with the deepest imaging reaching a point-source depth of $m_{F277W, AB} \le 30.2 \rm{\,mag}$ \citep{Eisenstein2026}. JADES has also obtained parallel MIRI imaging \citep[for a full description, see][]{Alberts2026}, with deep F770W observations reaching a depth of $m_{F770W} \le 27.5$ over 10 $\rm{arcmin}^2$ in GOODS-S \citep{Eisenstein2026}. In GOODS-S, medium-depth MIRI parallel imaging is also available, covering $21\,\rm{arcmin}^2$ at F770W, F1280W, and F1500W to a limiting depth of $m_{F770W} \le 25.6$. In GOODS-N, the medium-depth MIRI imaging covers 9 $\rm{arcmin}^2$ at F770W and F1280W, reaching a point-source depth of $m_{F770W} \le 25.7$ \citep{Eisenstein2026}.

Additional data from other \textit{JWST} surveys in overlapping regions within the JADES NIRCam footprint have been reduced alongside the JADES data using the same pipeline; these data originate from the JWST Extragalactic Medium-band Survey \citep[JEMS;][]{Williams2023}, First Reionization Epoch Spectroscopic Complete (FRESCO) program \citep{Oesch2023}, and the JADES Origins Field \citep[JOF;][]{Eisenstein2025}, providing additional depth and coverage in the following medium-bands: F162M, F182M, F210M, F250M, F300M, F350M, F430M, F460M, and F480M. The combined imaging mosaics have been released as part of JADES DR5 by \citet{Johnson2026}. Ancillary data from the \textit{HST} Legacy Field \citep[HLF;][]{Illingworth2016,Whitaker2019} mosaics are also combined with the JADES DR5 imaging to provide coverage in the \textit{HST}/ACS F435W, F606W, F775W, F814W, F850LP bands and the \textit{HST}/WFC3 F105W, F125W, F140W, and F160W bands. 

As part of the JADES DR5, the measured photometry, photometric redshifts, and value-added catalogs of galaxy physical properties are available at the Mikulski Archive for Space Telescopes (MAST)\footnote{\href{https://doi.org/10.17909/8tdj-8n28}{https://doi.org/10.17909/8tdj-8n28}}.
We describe the JADES DR5 catalogs we use in this work in the following subsections. 
\label{sec:data}
\subsection{Photometry}
The JADES DR5 imaging mosaics \citep[see][]{Johnson2026} created multi-band NIRCam data
with a plate scale of 0.03$^{\prime\prime}$/pixel. 
Using these mosaics, \cite{Robertson2026} released the JADES DR5 catalogs of multi-band photometric measurements for all sources. We briefly describe the source detection and photometric measurement here.

Using inverse-variance weighting, stacks of the long-wavelength mosaics were generated to form the detection image, while the higher-resolution short-wavelength stacks formed the deblending image. Segmentation maps were then constructed using \texttt{photutils} \citep{bradley2024} routines and sources were identified using a series of deblending methods. Using the dominant peaks within the deblended sub-regions, source centroids were computed as the SNR-weighted barycenter of pixels within a threshold significance of the peak SNR.  Applying 2D Gaussian regression modeling of the detection image profiles yielded estimates of various source properties (semi-major axis, semi-minor axis, and position angle), from which the Kron radius was measured. Model point-spread functions (PSFs) were then simulated for each filter mosaic and used to construct common-PSF mosaics convolved to the F444W image resolution.

Forced photometric measurements performed with apertures of various shapes and sizes are reported for every source; the photometric catalogs provide forced photometry measured with six different circular apertures with radii ranging from 0.1-0.5$^{\prime\prime}$ and ellipsoidal apertures using the measured Kron radius. In this work, we make use of the Kron aperture photometry measured from the common-PSF mosaics.

\subsection{Stellar Populations}

To perform our analysis of deviations from the SFMS, we require detailed star-formation histories, stellar masses, and redshifts. \cite{Duan2026}, hereafter \citetalias{Duan2026}, provided physical properties inferred from spectral energy distribution (SED) modeling for all sources within JADES DR5, which we make use of in this work. In the following sub-section, we briefly summarize their procedure (for a full description, we refer the reader to Section 3 in \citetalias{Duan2026}). 

\citetalias{Duan2026} used \texttt{Prospector} \citep{Johnson2021}, a flexible Bayesian forward-modeling framework to derive constraints on stellar populations sourced from the Flexible Stellar Population Synthesis \citep[FSPS;][]{Conroy2009} library with the MESA Isochrone \& Stellar Tracks \citep[MIST,][]{Conroy2016}, MILES spectral library \citep{Vazdekis2015}, and a Chabrier IMF between the mass range of 0.08-120 $\rm{M_\odot}$ \citep{Chabrier2003}. To perform the stellar population synthesis (SPS) calculations, they implemented the \texttt{Parrot} neural network emulator \citep{Mathews2023}, which accelerates the computations by a factor of $10^{3-4}$ and thereby enables the detailed modeling of many physical conditions.   

They defined a model with 18 free parameters, inferring the redshift, stellar mass, star-formation history, stellar and gas-phase metallicities, and parameters describing dust attenuation/emission and a potential AGN contribution. Nebular continuum and emission properties were self-consistently determined using the \texttt{CLOUDY} photoionization modeling framework \citep{Byler2017}. The \cite{Draine2007} emission templates including contributions from silicates, graphites, and polycyclic aromatic hydrocarbons (PAHs) were used to model the far-IR dust emission. Dust attenuation was modeled using a two-component model \citep{Charlot&Fall2000, Noll2009} describing universal attenuation owing to the diffuse ISM following \citep{Calzetti2000} and the additional attenuation resulting from a birth-cloud component impacting light from young stars ($\rm{\le 10 Myr}$). Additionally, they included AGN emission using the \cite{Nenkova2008a, Nenkova2008b} CLUMPY models, allowing parameters describing the strength of the AGN contribution to vary. 

To prevent spurious solutions, they adopted a number of physically motivated priors. Following \cite{Wang2023}, they assumed the normalized redshift-dependent stellar mass function defined by \cite{Leja2020} and the \cite{Gallazzi2005} mass-metallicity relation as priors on the stellar mass and stellar metallicity respectively. To infer the star-formation history, they constructed a non-parametric SFH with seven age bins, fitting for the logarithm of the SFR ratios between consecutive age bins. They introduced a new empirical prior that assumes galaxies evolve along the SFMS, while allowing scatter off this prediction; to first order, this prior links SFHs with the underlying baryon accretion driven by halo growth and therefore provides an informative view of the typical evolution of galaxies, while also capturing rapid starburst and/or quenching events.

As part of JADES DR5, \citetalias{Duan2026} provide catalogs of the inferred physical properties for all JADES DR5 sources in GOODS-S and GOODS-N with a fiducial suite of runs applying their SED modeling to the available \emph{HST} ACS/WFC3 and \emph{JWST} NIRCam photometry. \citetalias{Duan2026} also provide several value-added catalogs describing the inferred properties for the additional runs they perform including \emph{JWST} MIRI photometry and/or fixing the redshift to the spectroscopic value (see Section \ref{subsec:redshifts}) where such observations are available. 
Throughout this work, we use the physical properties inferred from the fiducial runs for the majority of sources and substitute values inferred from the additional runs performed including MIRI photometry and/or fixing the redshift to a spectroscopic value where available.

\subsection{Redshifts}
\label{subsec:redshifts}
All sources within JADES include at least one measure of photometric redshift: the JADES DR5 photometric catalogs described in \cite{Robertson2026} provide photometric redshift estimates for every source, obtained from template-fitting with \texttt{EAZY} \citep{Brammer2008}; additionally, almost every source within JADES has a \texttt{Prospector}-inferred photometric redshift provided in the \citetalias{Duan2026} value-added catalogs where the SED modeling converged to a solution. As we rely on the physical properties inferred from the \citetalias{Duan2026} catalogs for our SFMS analysis, we consistently use the associated \texttt{Prospector}-inferred photometric redshifts they infer for all galaxies.

A large number of galaxies within the JADES footprint also have measured spectroscopic redshifts from a variety of sources. \cite{Puskas2025_mergerhistory,Puskas2026} provide a compilation of all spectroscopic redshifts in GOODS-S and GOODS-N, obtained from cross-matching the positions of sources with various spectroscopic measurements to those in JADES DR5 and accounting for systematic astrometric offsets when necessary. For a full review of the source observations included in the compilation, we refer the reader to Section 2.3 of \cite{Puskas2025_mergerhistory} and Appendix A of \cite{Puskas2026}. When available, we substitute the spectroscopic value as the best-estimate redshift for galaxies in our sample.


\subsection{Sample Selection}
To analyze the influence of local galaxy environment across cosmic time, we require a galaxy sample that covers a wide redshift range, is reasonably complete, and has well-constrained physical properties. We apply the following criteria to create such a sample from the JADES DR5 catalogs:
\begin{itemize}
    \item \underline{\textit{Redshift}:} We select galaxies between redshifts $1<z\le8$ using the \texttt{Prospector}-inferred photometric redshifts for the bulk of our sample and substituting spectroscopic values where available. This reduces the number of galaxies to 328,956.
    \item \underline{\textit{Flux threshold:}} We impose a threshold flux of $\ge 15$ nJy at F444W (the broadest filter with the most coverage for JADES sources) to ensure we select a reasonably complete sample, using the Kron aperture fluxes. This cut removes an additional 185,749 galaxies, leaving a sample of 143,207.
    \item \underline{\textit{Physical properties:}} As we aim to investigate variations from the SFMS that may be subtle, it is crucial that we use well-constrained physical properties to perform this analysis. Using the $1\sigma$ posterior widths on the inferred physical properties provided by \citetalias{Duan2026}, we impose requirements that ensure a well-converged solution for photometric redshift $(z_{84} - z_{16} < 0.3 \cdot z_{50})$ and stellar mass $(\mathrm{log} \, \, M_{\star,_{84}} -\mathrm{log} \, \, M_{\star,_{16}} < 1 \, \mathrm{dex})$. To ensure precise estimates of the photometric redshift, we also impose a threshold on the number of JWST photometric bands used during fitting ($N_{\rm{bands,NIRCam}} \ge 6$). These cuts remove an additional 70,241 galaxies, leaving a remaining 72,966 galaxies.
    \item \underline{\textit{AGN/LRD-free:}} To trace the influences of environment on deviations above and/or below the SFMS, we ensure that we remove galaxies that reflect such behavior due to other phenomena, primarily AGN contribution and/or little red dots (LRDs). Using the flags provided in the DR5 stellar population catalogs, we remove an additional 320 galaxies that are spectroscopically confirmed to be LRDs (where \texttt{flag\_LRD == 1}) or host an AGN (where \texttt{flag\_AGN == 1}), yielding a final sample of 72,646.
\end{itemize}
 
\section{Measuring Environmental Overdensity}
\label{sec:overdensity}
Methods that estimate the density field surrounding a galaxy can be
broadly categorized into two approaches. 
Some methods probe the surrounding density using a fixed number of the closest galaxy neighbors (hereafter referred to as ``nearest-neighbor'') whereas other methods use a fixed area/volume (hereafter referred to as ``fixed-aperture''). These different methods probe different scales of galaxy environment, with nearest-neighbor approaches serving as better tracers of the local, halo-scale environment of galaxies, whereas fixed-aperture methods are well-suited to trace the large-scale environment \citep{Muldrew2012}. For our purposes of investigating local environment, we implement a nearest-neighbor approach to serve as our primary environmental measure, described further in Section \ref{sec:sliding_window}.
\subsection{Background Density Estimation}
To define the galaxy environment, we need to determine the contrast between the individual local surface density of a galaxy and the mean background density. To obtain an estimate of the mean background density, we use the evolving UV luminosity function (LF) across a wide range of redshifts, covering the span $1<z\le8$ we analyze in this work.

\begin{figure*}
     \centering
     \begin{subfigure}[b]{0.49\textwidth}
         \centering
         \includegraphics[width=\textwidth]{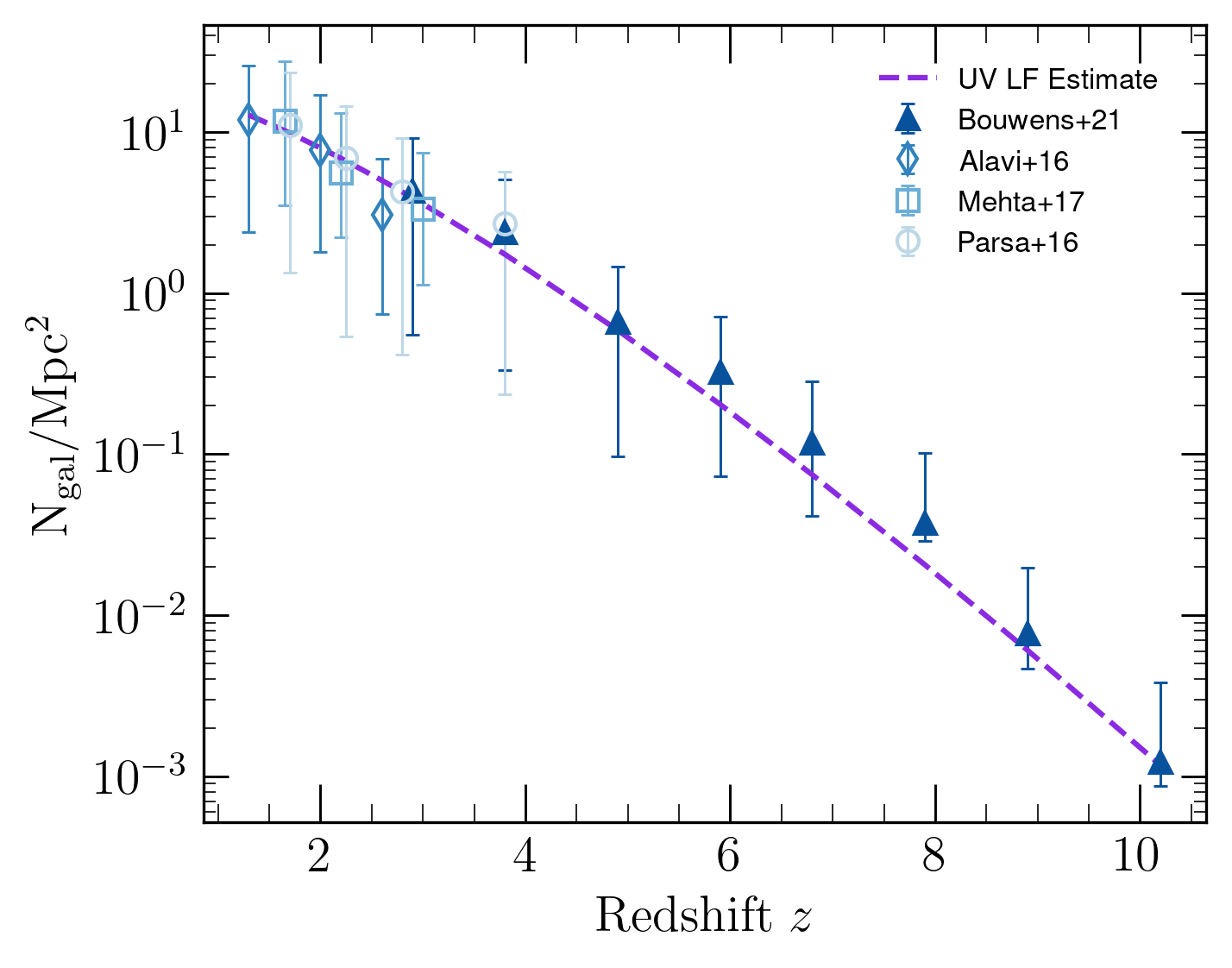}
         \caption{}
         \label{fig:uvlf_fit_multiple}
     \end{subfigure}
     \hfill
     \begin{subfigure}[b]{0.49\textwidth}
         \centering
         \includegraphics[width=\textwidth]{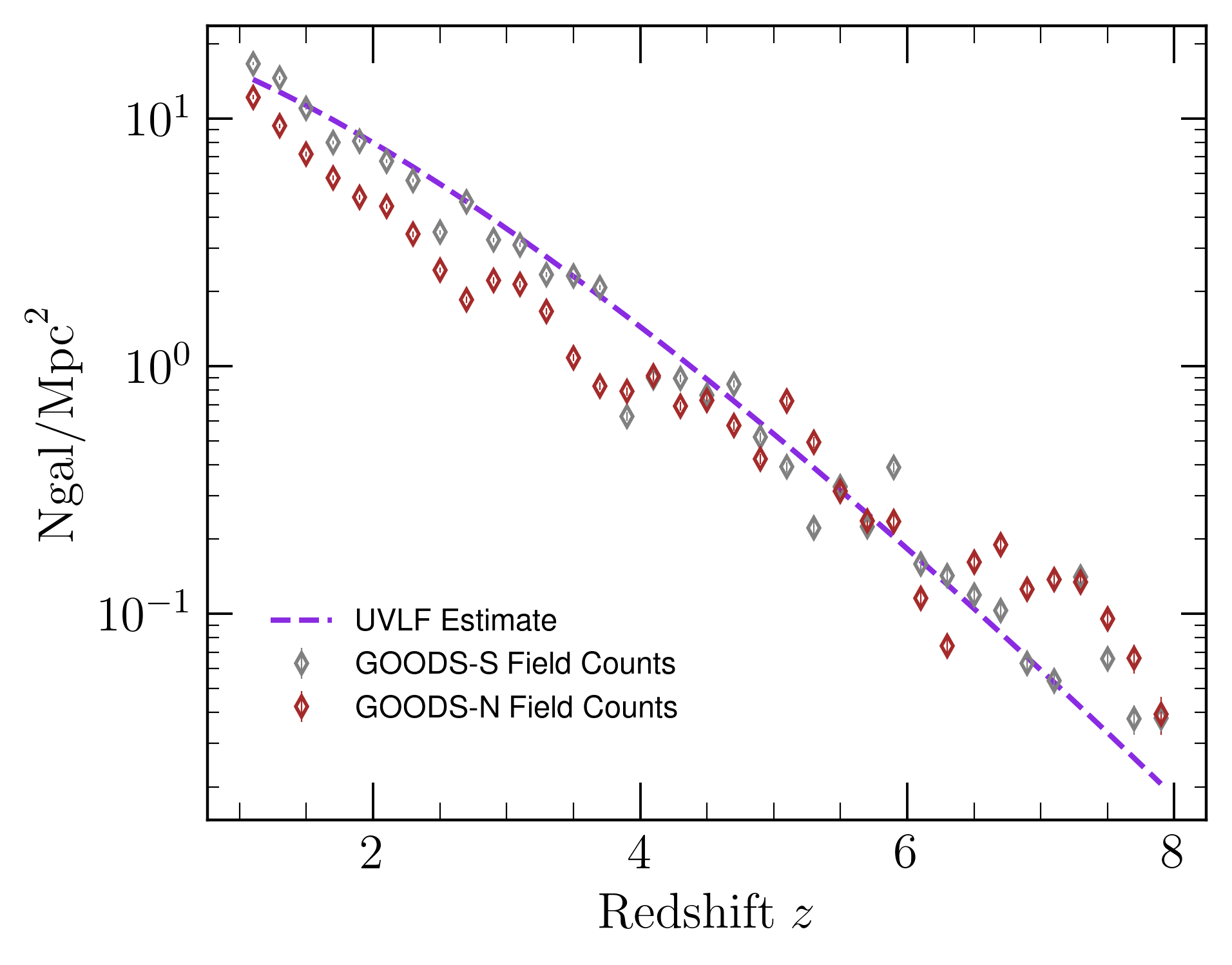}
         \caption{}
         \label{fig:uvlf_estimate_calib}
     \end{subfigure}

        \caption{\textit{(Left):} Estimates of the expected number density computed by integrating the UV LF down to a limiting magnitude of $m_{AB} = 28.45$ using the MLE Schechter parameters obtained at various redshifts between $1.7<z<10$. The error bars represent the marginal uncertainty on the expected number density, computed allowing the normalization $\phi$ to vary while keeping the slope and characteristic magnitude fixed to the MLE values. The purple dashed line shows the fitted estimate of the mean background density as a function of redshift to the number densities computed using the MLE parameters. \textit{(Right):} Comparison of the UV LF estimate of the mean number density to the field densities in our sample's footprint in GOODS-S and GOODS-N, obtained by taking the ratio of the galaxy number counts to the field surface area within redshift bins. The UV LF estimate of the mean density shows good agreement with the field densities in GOODS-S, but offers a smoothly varying estimate that enables a less noisy measure of the environmental density contrasts.}
        \label{fig:background_density}
\end{figure*}

For $z>2.5$, we use the best-fit Schechter parameters (characteristic magnitude $M^\star$, faint-end slope $\alpha$, and normalization $\phi$) of \cite{Bouwens2021}, defined up to $z\sim10$. To obtain robust estimates at the lower redshifts in our sample $1<z\le2.5$, we obtain various best-fit parameters of the UV LF that cover this redshift range and make use of UV observations and/or a broad range of multi-band photometry, including the parameters of \cite{Alavi2016}, \cite{Parsa2016}, and \cite{Mehta2017}. Integrating these various UV LFs down to the limiting magnitude of our sample (15 nJy, equivalent to $m_{AB} \sim 28.5$) provides an approximation of the expected number density at the corresponding redshifts, shown in Figure \ref{fig:uvlf_fit_multiple}. The markers indicate the expected number density generated from the maximum likelihood estimate (MLE) of the UV LF parameters reported in the literature. While the upper/lower bounds on the best-fit parameters are provided, the parameter uncertainties are correlated, limiting the ability to determine the marginal uncertainty on the expected number density without the full posteriors. As an approximation, we show the marginal uncertainty on the number density varying the normalization $\phi$ while fixing the faint-end slope and characteristic magnitude to the MLE values as the error bars in Figure \ref{fig:uvlf_fit_multiple}. To derive a smoothly varying estimate of the expected number density as a function of redshift, we fit a curved power-law parametrization only to the number densities estimated by the MLE parameters, as the full parameter posteriors are needed for a formal fit. 

In Figure \ref{fig:uvlf_estimate_calib}, we show the comparison of the mean number density obtained from the UV LF fitted estimates at the redshift bins used in this work. We compare the UV LF mean density estimate to the number densities in the GOODS-S (gray markers) and GOODS-N (brown markers) fields, defined as the ratio of the number of galaxies to the surface area covered by the field (approximated using a concave hull\footnote{Implemented using the \texttt{ alphashape} algorithm to generate a concave hull polygon, and estimating the surface area with the \texttt{area} attribute.}) within a given redshift slice. The field-to-field variations in the estimate of the number density with redshift are significant, highlighting the importance of using the smoothly varying UV LF estimate.

The field surface density estimates in GOODS-S agree well with the UV LF approximation, indicating that the UV LF estimate can be reasonably used to describe the mean density within this field. We note that field surface density estimates in GOODS-N lie below that of the UV LF at redshifts $z\lesssim5$; however, this discrepancy may indicate a general underdensity within our coverage of the GOODS-N field relative to the mean cosmic density at these redshifts rather than a shortcoming with the UV LF estimate. Given the agreement within GOODS-S, we therefore use the UV LF approximation to define the background density at the redshifts of interest throughout the remainder of this work.

\begin{figure*}
    \centering
    \includegraphics[width=\textwidth]{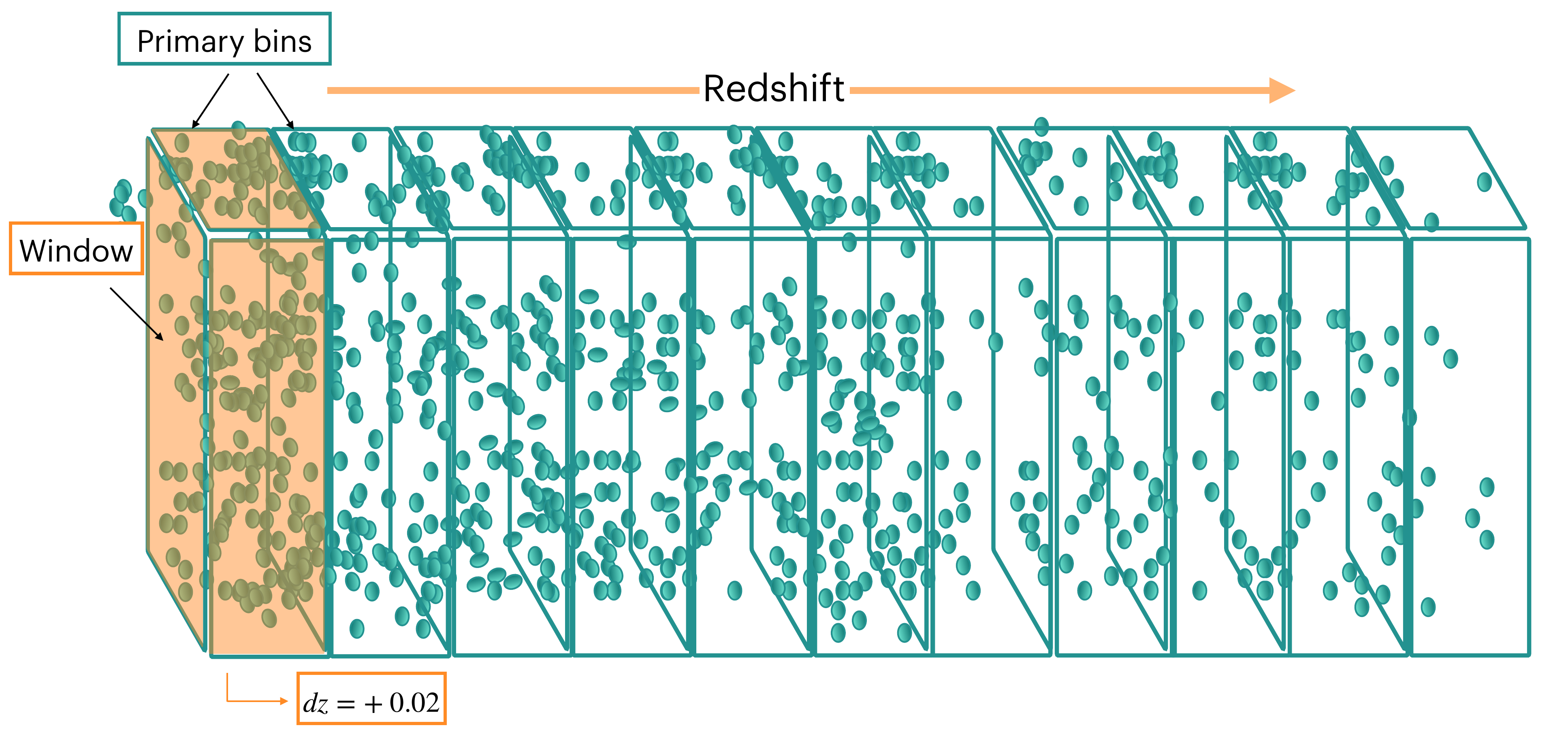}
    \caption{Illustration of the iterative sliding window measurement used to derive our estimate of the local surface density. The teal points indicate individual galaxies; the rectangular teal boxes represent the primary redshift bins in our sample (of width $\Delta z = 0.2$). The orange-shaded rectangular box represents the sliding redshift window in which we compute the local surface densities. We perform our measurement of the local surface density starting with the near-edge of the window aligned with the near-edge of a primary bin; we then shift the window over by $dz = 0.02$ until the near-edge of the window is aligned with far-edge of a primary bin, recomputing the local surface density for galaxies in the main bin considering potential neighbors within each shifted redshift window. The maximum of the recomputed local surface densities within the shifted windows is taken as the primary density measure for a galaxy. } 
    \label{fig:sliding_window_illustration}
\end{figure*}

\subsection{Local Surface Density}
\label{sec:sliding_window}
We approximate the individual local surface densities for galaxies in our sample using the area to the fifth nearest-neighbor in projected planes of width $\Delta z = 0.2$.  As the bulk of redshifts from our sample are sourced from photometric estimates, the local densities computed are susceptible to broad uncertainties characteristic to photometric redshift estimation. To account for these uncertainties, we iteratively compute the local surface densities in a sliding redshift window of width ($\Delta z = 0.2$), shifted by a small amount in redshift $dz = 0.02$ with each iteration. We describe this measurement below and provide an illustration of the involved steps in Figure \ref{fig:sliding_window_illustration}.
\begin{enumerate}
    \item We divide our sample into redshift bins of width $\Delta z = 0.2$ (hereafter referred to as primary bins) using the best-estimate redshifts (median \texttt{Prospector}-inferred photometric redshift or the best spectroscopic value). Across the full redshift range of our sample ($1<z\le8$), we define a total of 35 primary bins.
    \item Starting at the lower boundary of a primary bin, we define a redshift window of the same width as the primary bins ($\Delta z = 0.2$). At this stage, all galaxies in the window are the same as in the primary bin.
    \item For all galaxies in the primary bin, we determine the local surface densities using galaxies in the redshift window as potential neighbors for the projected area estimates. We record the measure of the local surface density within the redshift window.
    \item We then slide the window over by $dz = 0.02$ (1/10 of the primary redshift bin width). For all galaxies in the primary bin, we recompute the local surface densities  using all galaxies in the shifted window as potential neighbors. We append the local density measures in the shifted window to those recorded from the prior window.
    \item We continue to slide the redshift window over by $dz = 0.02$, recomputing and recording the local surface densities at each shifted location, until the lower boundary of the redshift window reaches the upper boundary of the primary bin.  
    \item We repeat this procedure for each primary redshift bin.
\end{enumerate}
Every galaxy in a primary bin therefore has ten measures of its local surface density, corresponding to the measures obtained from the sliding window, offering density measures from incrementally different populations of neighboring galaxies.

\begin{figure*}
    \centering
    \includegraphics[width=\textwidth]{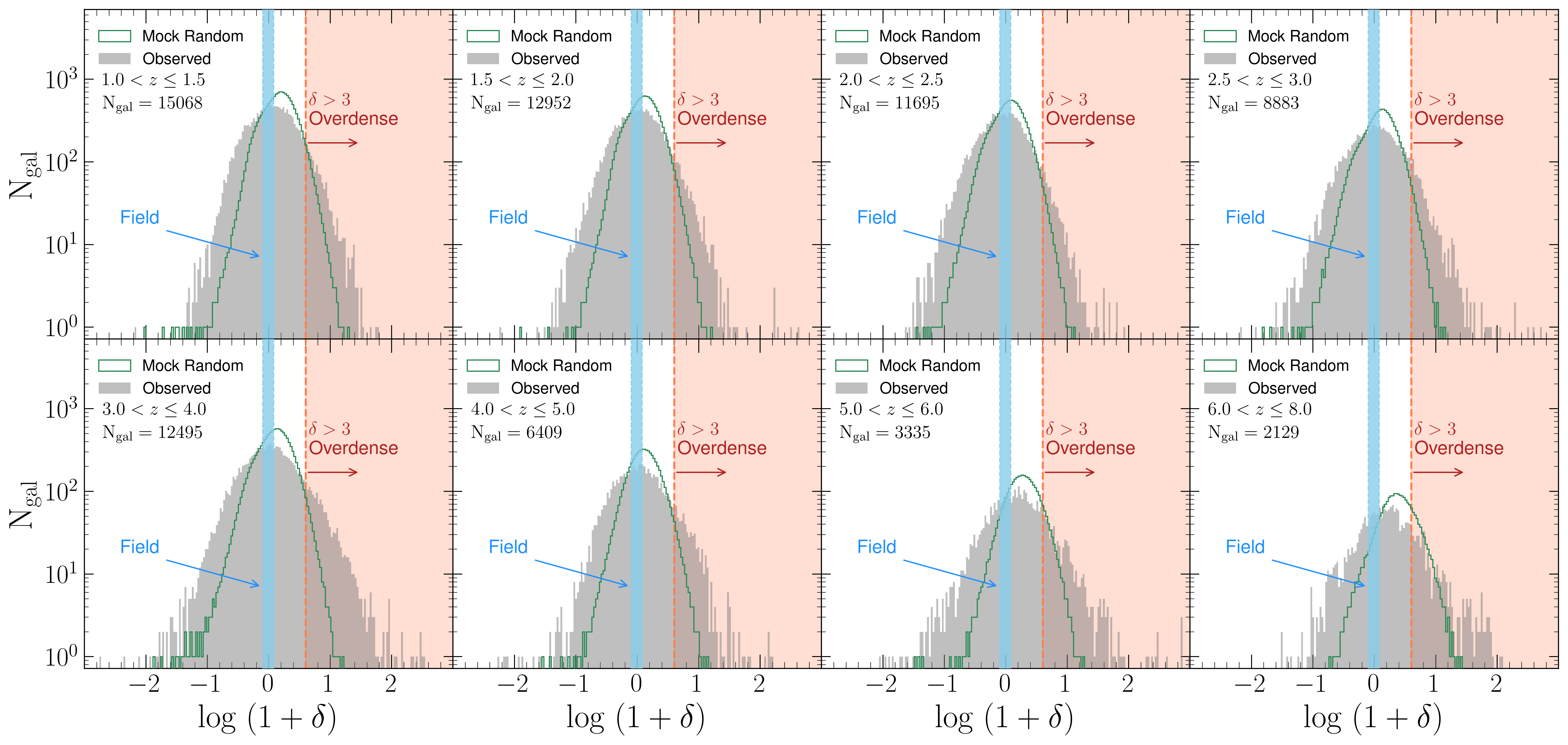}
    \caption{Distributions of density contrasts (gray histograms) measured to the projected fifth nearest-neighbor in various redshift bins spanning $1<z<8$, with increasingly wider redshift bins shown in the top-left to bottom-right panels to account for the smaller number counts at high-redshift. Within each panel, the blue-shaded region between $|  \delta| < 0.2$ represents the population we designate as existing in the field (with local densities comparable to the mean cosmic density). The orange dashed line at $\delta =3$ highlights the threshold density contrast above which we define the population of galaxies in overdensities (with local densities a factor of 4 larger than the mean density). The green histogram represents the expected distribution of $\delta$ for a random, uniform distribution of galaxies within the same geometry of the JADES footprint in GOODS-S and GOODS-N.}
    \label{fig:density_contrasts}
\end{figure*}

We then determine the density contrast $\delta = (\Sigma/ \bar{\Sigma}) - 1$, where $\Sigma$ corresponds to the individual local galaxy density and $\bar{\Sigma}$ refers to the mean background density at the corresponding redshift window. The maximum of the measured window density contrasts for each galaxy is assigned as the primary density contrast measure and is used throughout the rest of this work. Figure \ref{fig:density_contrasts} presents the distributions of the measured overdensities for our sample, with panels subdivided by redshift bins. These redshift bins differ from the primary bins used to compute the density contrast (of width $\Delta z = 0.2$); the redshift bins displayed in Figure \ref{fig:density_contrasts} (and all other subsequent figures) are wider, with edges defined to show subsets of comparable sizes across panels. To highlight the regions of the observed distributions that represent clustering, we show the expected distribution for $\delta$ (green histogram) generated for a mock sample distributed randomly within the geometry of the JADES footprint for our sample.

We identify galaxies in overdense environments as those that populate the tail of the observed distributions, defining a threshold overdensity value to be four times that of the background density at all redshift ranges ($\rm{\delta >3}$). For comparisons of how the subsequent trends with star-formation differ with varying overdensity thresholds, we refer the reader to Appendix \ref{appendix:overdensity_threshold}, where we show comparable results for higher overdensity thresholds. We identify galaxies within the field as those having an overdensity close to zero ($|\delta| < 0.2$).

\subsection{Shortcomings and Caveats with Environmental Measure}
Ideally, to trace the true surrounding neighbors of a galaxy, proximity should be defined with respect to transverse positions and line-of-sight distances determined from
high-precision redshifts. We use spectroscopic redshifts when available but photometric redshifts inform the bulk of our distance estimates. This feature of 
our dataset motivates our adoption of projected overdensity estimates from galaxy nearest-neighbors that span redshift ranges comparable to the typical uncertainty on the photometric redshifts of the galaxies selected from JADES DR5.
Within the projected planes, however, the nearest-neighbors to a galaxy will be identified only by proximity in transverse position, which may not reflect the true volume densities within 3D space. 

The primary limitation of projected environmental density estimates is that surrounding galaxies in close proximity to a galaxy along the transverse directions may be identified as the nearest-neighbors in the projected plane but lie at large separation along the line-of-sight axis. The iterative sliding-window overdensity measurement we employ allows the nearest-neighbors of a galaxy to be sourced from an adjacent redshift bin, which helps to account for the impact of photometric redshift uncertainties on the overdensity estimates. However, the method is still susceptible to spurious nearest-neighbor identification from foreground or background galaxies in projection.

To investigate the impact of such spurious density estimates on our environmental measure, we use a sample of synthetic galaxies derived from the Deep Realistic Extragalactic Model \citep[DREaM;][]{Drakos2022}. For an analysis of the projected overdensity estimates, we refer the reader to Appendix \ref{appendix:dream}. In summary, we apply our method to the mock galaxies to obtain projected environmental overdensity estimates in sliding redshift windows of width $\Delta z = 0.2$. Using the known redshifts of the mock galaxies, we compute the volume densities of the galaxies in 3D comoving space. We then compare the projected environmental overdensity measure ($\delta_{2D}$) to the 3D overdensity ($\delta_{3D}$), shown in Figure \ref{fig:dream_density_contrast_comp}. On average, the 2D and 3D overdensities track each other. We note that the projected overdensities show considerable scatter relative to the 3D overdensity, although the scatter improves at high overdensities. Without a sample with complete spectroscopic redshifts, we cannot eliminate all projection effects that can induce scatter in the agreement between 2D and 3D overdensities. We proceed with our environmental measure in this work noting that the 2D-3D agreement is most reliable for large overdensities and spurious transverse-proximity may dilute environmental trends we aim to analyze.

\section{Star-formation and Local Environment}
Using our measures of local environment and the inferred physical properties available for our sample, we explore the connections between environmental density and star-formation. In this section, we present our analysis of global trends between deviations from the SFMS and local environment, probed by the density contrast $\delta$. Additionally, we compare the typical star-formation histories of galaxies in overdense environments relative to a control subset of galaxies in the field.

\begin{figure*}
    \centering
    \includegraphics[width=\textwidth]{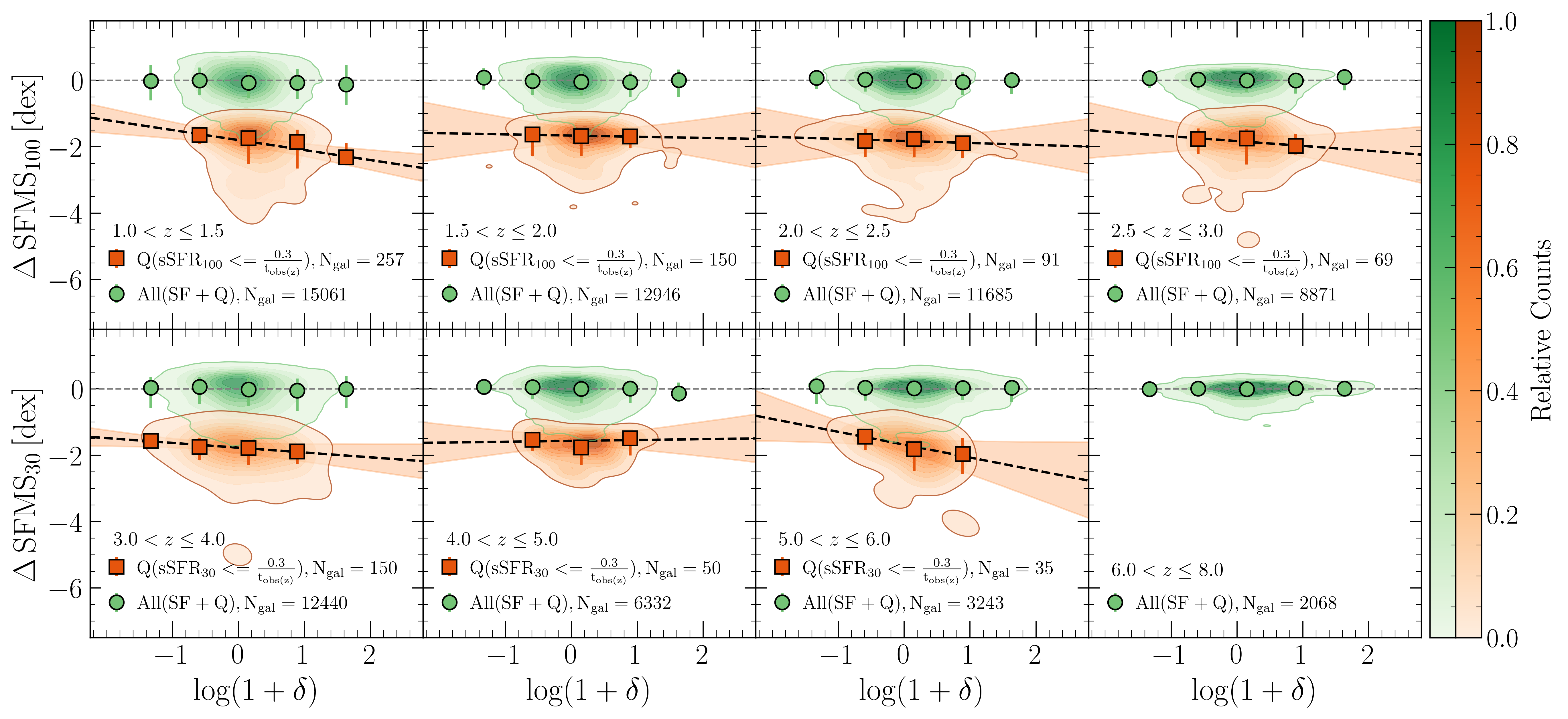}
    \caption{Offsets from the SFMS, as a function of local environment ($\delta$), using a log-linear SFMS parametrization fitted to the inferred properties provided by \citetalias{Duan2026}. Panels are ordered from top-left to bottom-right by redshift, with increasingly wide redshift bins from $1<z\le8$ to account for decreasing sample sizes at higher redshift. The top panels show the offsets defined relative to $\rm{SFR_{100Myr}}$ and the bottom panels show those defined relative to $\rm{SFR_{30Myr}}$, to account for the shorter SFHs at higher redshift. Within each panel, we plot the KDE contours representing the joint $\rm{\Delta SFMS}$-$\rm{log(1+\delta)}$ distributions for all galaxies (green) and a low sSFR population of galaxies we define as the quenched (Q) subset (orange). In the full sample, offsets from the SFMS are centered about zero (gray dashed line) as shown by the binned medians (green circle). In the quenched subset, we observe a slight trend of larger negative offsets from the SFMS toward higher overdensity, as indicated by the binned medians (orange squares) and the slope of linear fits shown by the black dashed line, with shaded regions corresponding to the marginalized 16-84th percentiles of the fitted $\Delta \rm{SFMS}$ relation.}
    \label{fig:delta_sfms}
\end{figure*}

\label{sec:results}
\subsection{Global Trends with Offsets from the SFMS}
With the star-formation histories and stellar masses available for our full sample, we explore the variations from the SFMS as a function of local environment. To define the SFMS, we use a log-linear parametrization defined in Equation 18 of \citetalias{Duan2026}, 
\begin{equation}
  \label{eq:schreiber_sfms}
  \rm{log_{10} \frac{SFR_t}{M_\odot yr^{-1}} = \alpha \, log_{10}\left( \frac{M_\star}{10^{10} M_\odot}\right) + \beta + \mathcal{N}(0, \sigma_{int})},
\end{equation}
\noindent
fitted to the DR5 \texttt{Prospector}-inferred properties with the slope $\alpha$, normalization $\beta$, and intrinsic scatter $\sigma_{int}$ allowed to vary as free parameters. For a full description of the fitting procedure, we refer the reader to Appendix C in \citetalias{Duan2026}. In summary, the Bayesian constraints for these parameters are determined using the \cite{Hogg2010} likelihood function that enables fitting linear relations with intrinsic scatter and uncertainties on both variables. To characterize precise offsets from the SFMS, we use the parameters fitted specifically to the SFRs and stellar masses for galaxies in our sample within the redshift bins defined in Figure \ref{fig:density_contrasts}, using the best-fit log-linear SFMS over 30Myr and 100Myr averaging timescales.

We then determine the difference between the SFR averaged over a timescale ($\rm{SFR_t}$) and the value that would place a galaxy of that mass and redshift on the SFMS defined at the corresponding timescale, referred to as the offset from the SFMS ($\rm{\Delta{SFMS_t}}$). At low-redshifts ($z\le3$), we compute offsets from the SFMS using the SFRs averaged over the past 100Myr in lookback time ($\rm{SFR_{100Myr}}$). To capture a proportional fraction of the SFHs at higher redshifts, we define SFMS offsets relative to the $\rm{SFR_{30Myr}}$ measures for galaxies beyond $z>3$.

We present these offsets from the SFMS as a function of the local galaxy environment ($\delta$) in Figure \ref{fig:delta_sfms}. The redshift evolution of the trends between the $\rm{\Delta{SFMS}}$ and local environment are shown across the panels, with the top panels showing the SFMS offsets computed with respect to SFRs averaged over 100Myr ($\rm{\Delta{SFMS_{100Myr}}}$) and bottom panels showing offsets averaged over 30Myr ($\rm{\Delta{SFMS_{30Myr}}}$). 

Within each panel, we show the kernel density estimates (KDE) of the joint $\rm{\Delta SFMS_t}$ and $\rm{log_{10}(1+\delta)}$ distributions to display the probability density of locations within the plane. The green contours represent all galaxies within a redshift bin, both star-forming (SF) and quenched (Q), with the green circles indicating the median offset in bins of the environmental density contrast. We overplot the KDE contours for a subset of low-SFR galaxies that we refer to as ``quenched,'' shown by the orange contours; we define this subset as those that have an averaged specific star-formation rate ($\rm{sSFR_t}$) less than the inverse of the age of the universe at the corresponding galaxy redshift ($\rm{t_{univ}(z)}$) scaled by $\sim$ one-third:
\begin{equation}
    \rm{sSFR_t \le \frac{0.3}{\rm{t_{univ}(z)}}},
    \label{eq:quench_thresh}
\end{equation}
where $t=$30Myr for $z>3$ and $t=$100Myr for $z\le3$. We define this cut following the typical threshold imposed on $\rm{sSFR_{100Myr}}$ to identify quiescent galaxies \citep[$\rm{sSFR_{100Myr} \le \frac{0.2}{\rm{t_{univ}(z)}}};$][]{Carnall2018, Baker2025_highz_quiescent}. However, we relax the threshold by allowing a slightly larger sSFR (increasing the numerator from 0.2 to 0.3) and define our threshold with the corresponding timescale over which we define the SFMS offset to explore the behavior of lulling and/or mini-quenched galaxies that are typical at high-redshift as well as quiescent galaxies. 

Across $1<z\le8$, the median offset of all galaxies in our sample remains centered about zero irrespective of the environmental density, showing that the majority of galaxies generally lie on the SFMS. Between $1.5<z\le6$, we observe weak trends between offsets from the SFMS and local environment for the quenched subset, with the distributions shown by orange contours and binned medians by the orange squares. In most redshift bins, the offsets below the SFMS decrease toward higher overdensity, as shown by the negative slopes of the linear fits to the median SFMS offsets. At $5<z\le6$, the negative trend between the offsets from the SFMS and environment is particularly prominent in comparison with the adjacent redshift bins, which is likely the result of larger spectroscopic coverage within this redshift bin sourced from the overdensities identified by \cite{Helton2024b} and \citep{Sun2024} using grism spectra. However, we note that environmental trends within some redshift ranges ($1.5<z\le2$ and $4<z\le5$) are inconclusive, as the median offsets appear consistent across the full environmental range.

At the lowest redshift bin ($1<z\le1.5$), we observe a clear trend between $\rm{\Delta {SFMS}}$ and local environment: toward higher overdensity (as $\delta$ increases), offsets from the SFMS become increasingly negative. This trend implies that a larger number of galaxies in high-density environments display lower star-formation rates and higher stellar masses than those typical of the SFMS. 

At $z>6$, almost all galaxies within our sample lie along the SFMS; hence, the number of galaxies meeting our threshold for the quenched subset is too small to form a statistically robust sample ($<3$ per environmental density bin). A number of features can explain the lack of a quenched subset in our sample between $6<z\le8$: galaxies within this epoch are both typically star-forming and observational biases tend toward detecting highly star-forming sources at high redshift relative to fainter quiescent/mini-quenched/lulling sources. Additionally, \citetalias{Duan2026} find that the scatter in the SFMS decreases toward high redshift when using SFRs averaged over larger timescales, as a considerable fraction of the SFHs of high-redshift galaxies occurs within the averaging timescale; this feature can also explain the smaller offsets below the SFMS we observe toward the highest redshifts in our sample.

\begin{figure*}
    \centering
    \includegraphics[width=\textwidth]{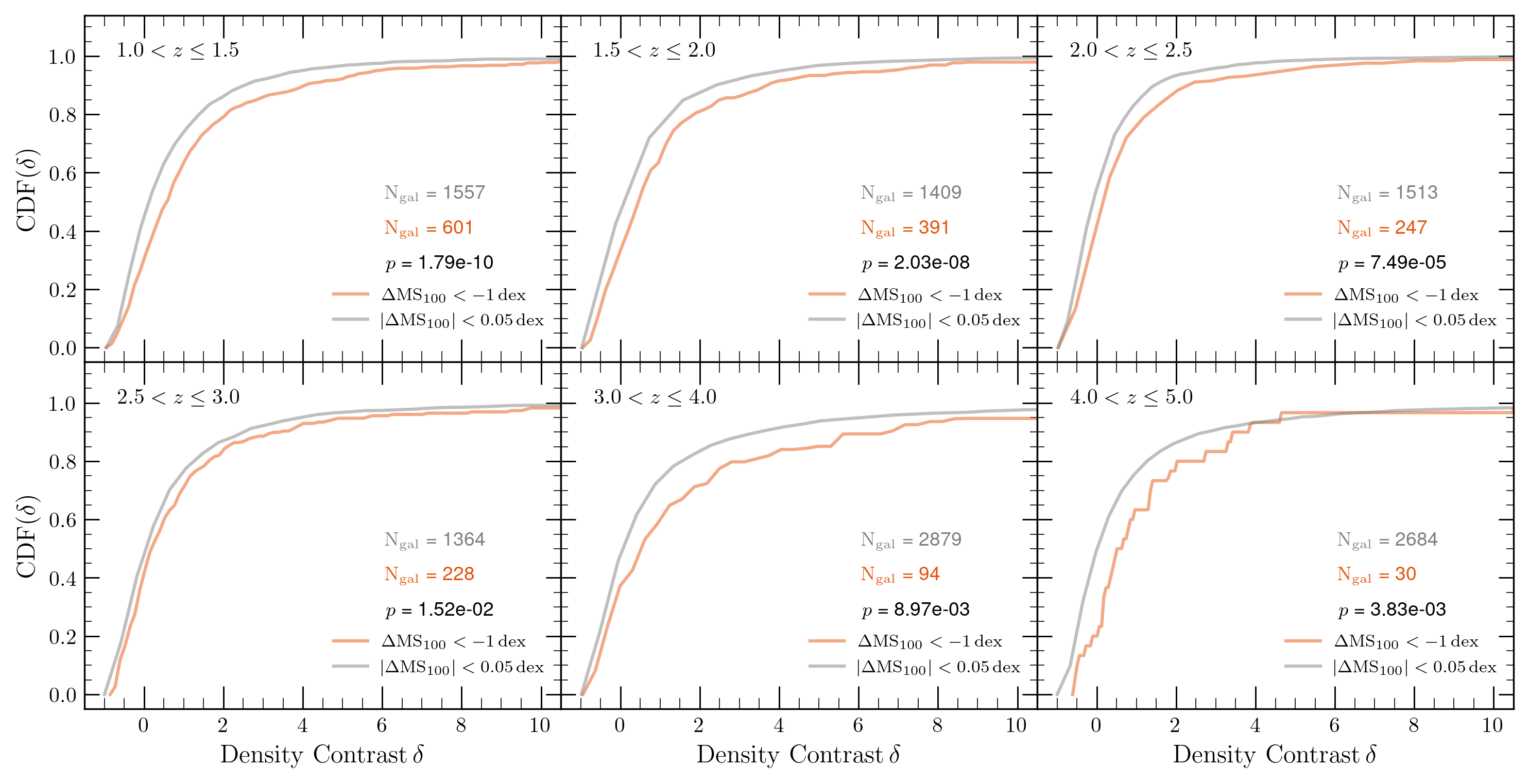}
    \caption{Cumulative distribution functions (CDFs) of galaxy environmental overdensity, comprising the full sample (gray line) and the subset lying an order of magnitude below the SFMS ($\Delta \rm{SFMS} < -1$dex; orange line) defined for star-formation histories averaged over the past 100Myr. Panels are ordered from top-left to bottom-right by redshift, with increasingly wide redshift bins from $1<z<5$ to account for decreasing sample sizes at higher redshift. }
    \label{fig:tail_stats}
\end{figure*}

To further explore the correlations we do observe between local environment and deviations below the SFMS, in Figure \ref{fig:tail_stats}, we compare the cumulative distribution functions (CDFs) of overdensity for the subset of galaxies with $\rm{sSFR_{100Myr}}$ ten times lower than the SFMS ($\rm{\Delta SFMS_{100Myr}} < -1 \, dex$; orange line) to a subset of galaxies lying close to the SFMS ($|\rm{\Delta SFMS}| < 0.05 \, dex$; gray line) within redshift bins. As galaxies in our sample at $z>5$ lie primarily on the SFMS when averaged over 100Myr, we limit this analysis to $z\le5$. We find that galaxies lying substantially below the SFMS ($\rm{\Delta SFMS} < -1 \, dex$) have a larger tail toward overdensities compared to those that reside close to the SFMS across $1<z<5$. Deviations below the SFMS are therefore associated with higher overdensity, indicating that quenched systems are more likely to exist in overdense local environments. Using a Kolmogorov-Smirnov (KS) test, we determine that the differences between the CDFs of these two populations are significant, having a $p$-value $<0.05$ up to $z<5$. Generally, the significance of this environmental dependence of galaxies below the SFMS increases with decreasing redshift, as the $p$-values determined by KS tests reflect higher significance (smaller values) for larger sample sizes with more distinct differences.

\begin{figure*}
    \centering
    \includegraphics[width=\textwidth]{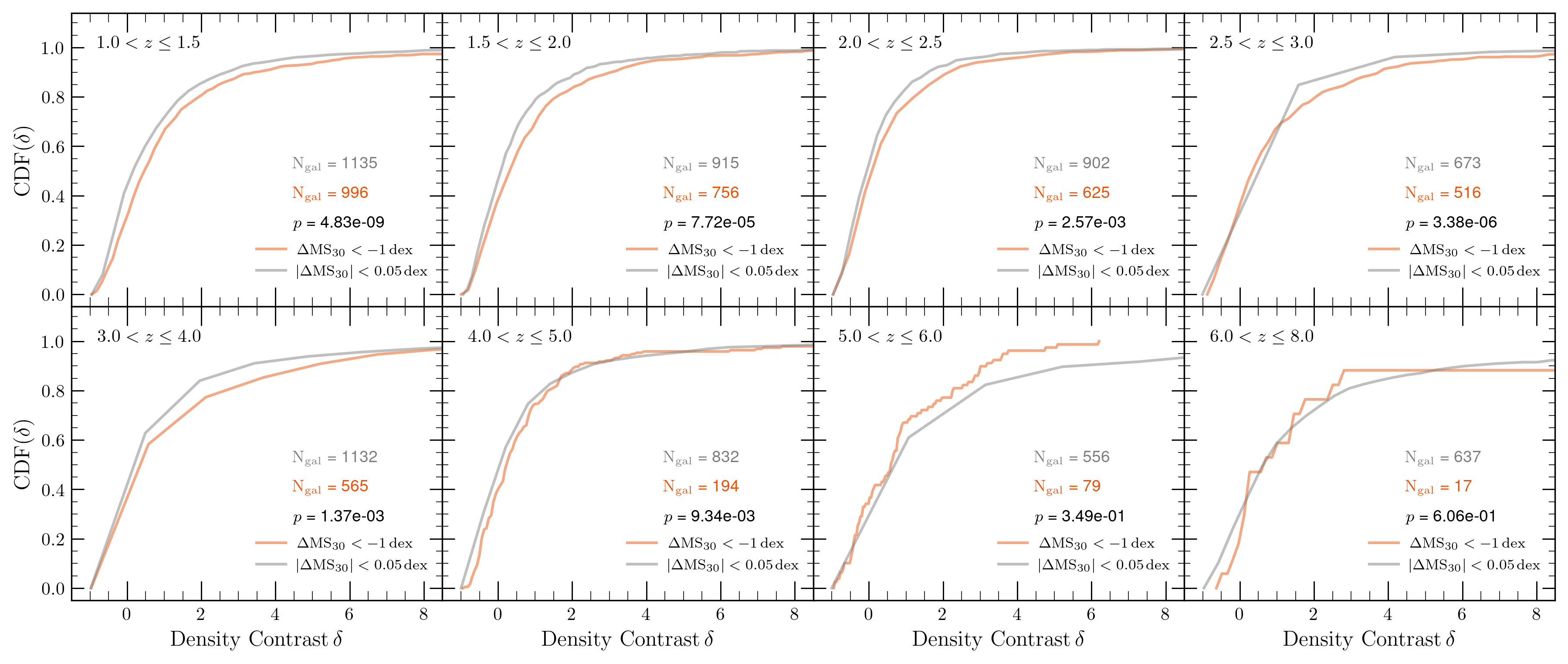}
    \caption{Cumulative distribution functions (CDFs) of galaxy environmental overdensity, comprising the full sample (gray line) and the subset lying an order of magnitude below the SFMS ($\Delta \rm{SFMS} < -1$dex; orange line) defined for star-formation histories averaged over the past 30Myr. Panels are ordered from top-left to bottom-right by redshift, with increasingly wide redshift bins from $1<z<5$ to account for decreasing sample sizes at higher redshift. }
    \label{fig:tail_stats_sfr30}
\end{figure*}

To probe the properties of high-redshift galaxies, we repeat the same analysis using sSFRs averaged over shorter timescales ($\rm{sSFR_{30Myr}}$) shown in Figure \ref{fig:tail_stats_sfr30}, now extending to the full redshift range of our sample. We observe consistent trends up to $z\le5$, with galaxies lying well-below the SFMS preferentially residing in higher density environments. At $z>5$, we find that this trend may possibly be reversed: galaxies lying close to the SFMS (gray line) are more likely to reside in high-density environments. This reversal in the trend between local environment and the SFMS may explain the observed trends at low-redshift, as the larger fraction of star-forming galaxies in overdensities at high-redshift may serve as the pre-cursors to the low-redshift quenched population. However, we note that the differences in the CDFs at $z>5$ do not reach statistical significance ($p$-value$>.05$), likely because the size of the population below the SFMS remains small at high-redshift, even when defined with respect to SFRs averaged over shorter timescales. 

\subsection{Properties of Galaxies in Overdensities}
We have shown that correlations between offsets from the SFMS and local environment may only be apparent at high overdensity. To further probe the SF properties of galaxies in high-density environments, we analyze a subset of our sample that we identify to be in overdensities (those having a density contrast $\delta > 3$) in comparison to a control subset of galaxies that we identify to be in the field (those having a density contrast equivalent to the background, $\delta \sim 0$).

\begin{figure*}
\hspace*{-2cm}
    \includegraphics[width=1.3\textwidth]{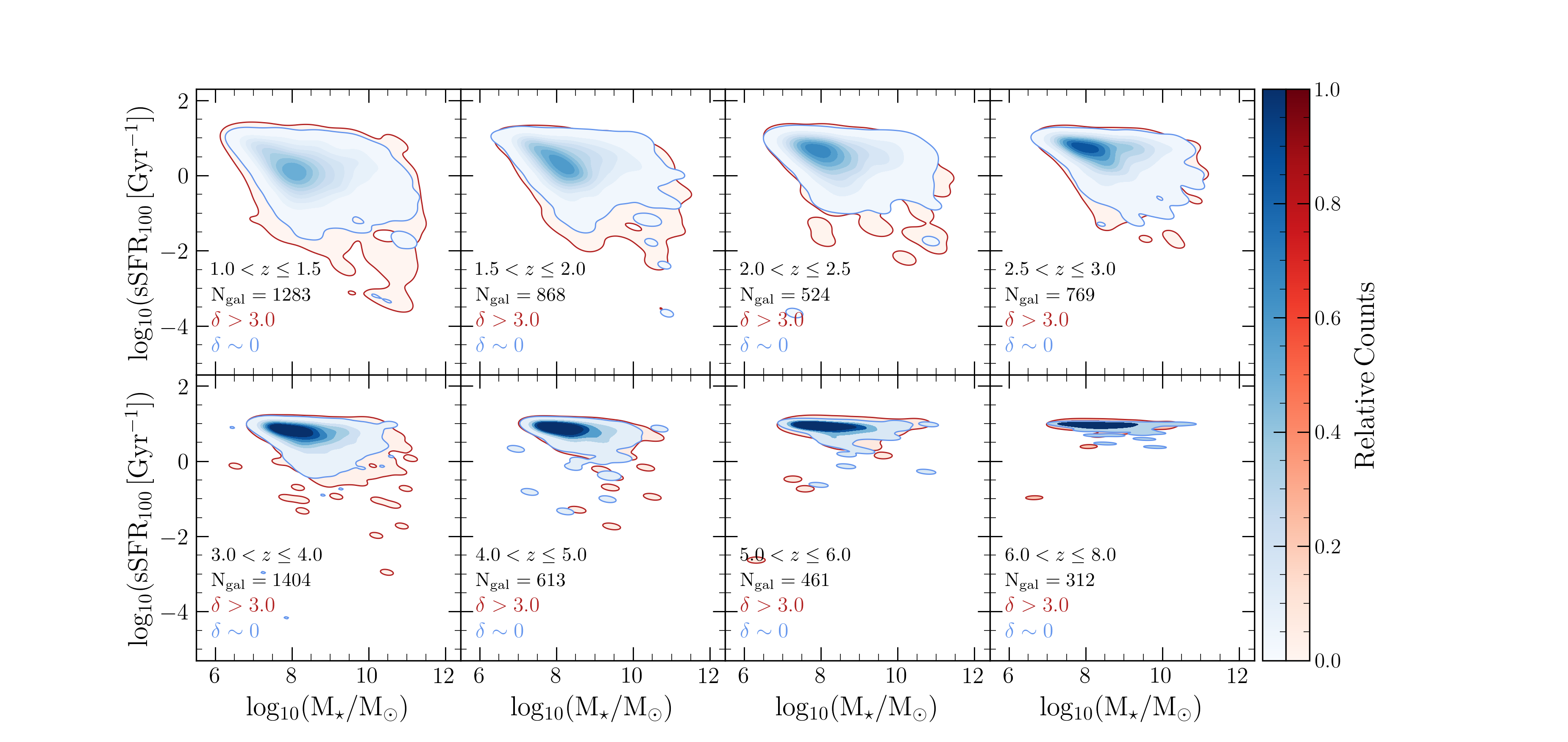}
    \caption{Kernel Density Estimate (KDE) of the joint average specific star-formation rate ($\rm{sSFR_{100Myr}}$) and stellar mass distributions, shown for galaxies in overdensities (red contours, $\delta > 3$) and the field (blue contours, $\delta \sim 0$). Contours represent the probability density of locations within the SFMS plane, with darker colors representing highly populated regions. Panels are sub-divided according to the distributions in various redshift bins spanning $1<z<8$, showing the evolution of the environmental influences on the $\rm{sSFR_{100Myr}} - M_\star$ distributions within the SFMS plane.  We select an equal number of galaxies in overdensities and the field within each redshift bin/panel, taking a random selection of the minimum sample size from the larger population. Most galaxies lie on the SFMS at all epochs; however, galaxies in overdensities show greater deviations below the SFMS toward low redshift.}
    \label{fig:photz_ssfr_ms}
\end{figure*}

In Figure \ref{fig:photz_ssfr_ms}, we present the redshift-evolution of distributions of $\rm{sSFR_{100Myr}}$ and stellar mass in the SFMS plane for all galaxies in overdensities  (red contours), with the panels showing the distributions within different epochs. We use a KDE of the joint $\rm{sSFR_{100Myr}}$ and stellar mass distributions to display the probability density of locations within the SFMS plane. To probe the impact of local environment, we also show the $\rm{sSFR_{100Myr}}$-$M_\star$ distributions for the selected control subset of field galaxies (blue contours) within each redshift bin. 

As the number of galaxies in overdensities and in the field are not equivalent in each redshift bin, we determine the minimum number of galaxies from the two subsets' sizes. We then randomly draw this minimum number of galaxies from the larger subset (without allowing replacement), such that an equal number of galaxies between overdensities and the field are compared in each redshift bin.

Across all redshifts, the locations with respect to the SFMS of galaxies in overdensities and in the field appear very similar. The most concentrated regions of the probability densities at all epochs are comprised of galaxies that form the SFMS. For both galaxies in overdensities and in the field, deviations from the SFMS are minimal at high redshift and become increasingly larger toward low redshift. We observe notable differences in the extent of the deviation from the SFMS between galaxies in overdensities and the field only at the most recent epoch ($1<z\le1.5$); galaxies in overdensities show greater deviations towards low $\rm{sSFR_{100Myr}}$ at high stellar masses ($\rm{log_{10} (M_\star/M_\odot) > 10}$) compared to those in the field, forming a tail off the SFMS that extends down to the massive quiescent zone. While this tail may be a signal of environmentally induced quenching at late times, we note that the signal remains subtle, as the probability density within the tail is low.

\subsection{Typical SFHs of Massive Quiescent Candidates in Overdensities}
Analyzing the locations of galaxies in overdensities and the field in the SFMS plane reveals a population of galaxies in overdensities at high stellar mass and low redshift that tails off towards lower star-formation rates. To gain further insight into the influence of high-density environments on galaxy evolution, we now explore the full star-formation histories of populations of high-mass and low sSFR galaxies in overdensities in comparison with a mass-matched subset of field counterparts.

Selecting all galaxies in overdensities meeting the quenched threshold we define in Equation \ref{eq:quench_thresh} ($\rm{sSFR_t < \frac{0.3}{t_{obs}(z)}}$) and stellar mass ($\rm{log_{10}(M_\star / M_\odot) > 10}$), we identify massive galaxy populations residing in dense local environments up to $z\sim3$ that are experiencing a decline in their SFHs. Beyond $z \sim3$, the majority of galaxies in our sample are predominantly star-forming, as expected by the predicted number densities of massive quiescent galaxies at high-redshift \citep{Baker2025_quiesc_num_dens}. These selections identify the subset of galaxies forming the quiescent tail from the SFMS at $1<z\le1.5$ whose properties we aim to investigate in greater detail. We then construct a mass-matched subset of field galaxies with $\rm{log_{10}(M_\star / M_\odot) > 10}$ and low $\rm{sSFR_t}$ with respect to the age of the universe at the corresponding redshift, choosing the field galaxy of closest mass for every overdensity quiescent candidate within each redshift bin. 

\begin{figure*}
    \centering
    \includegraphics[width=\linewidth]{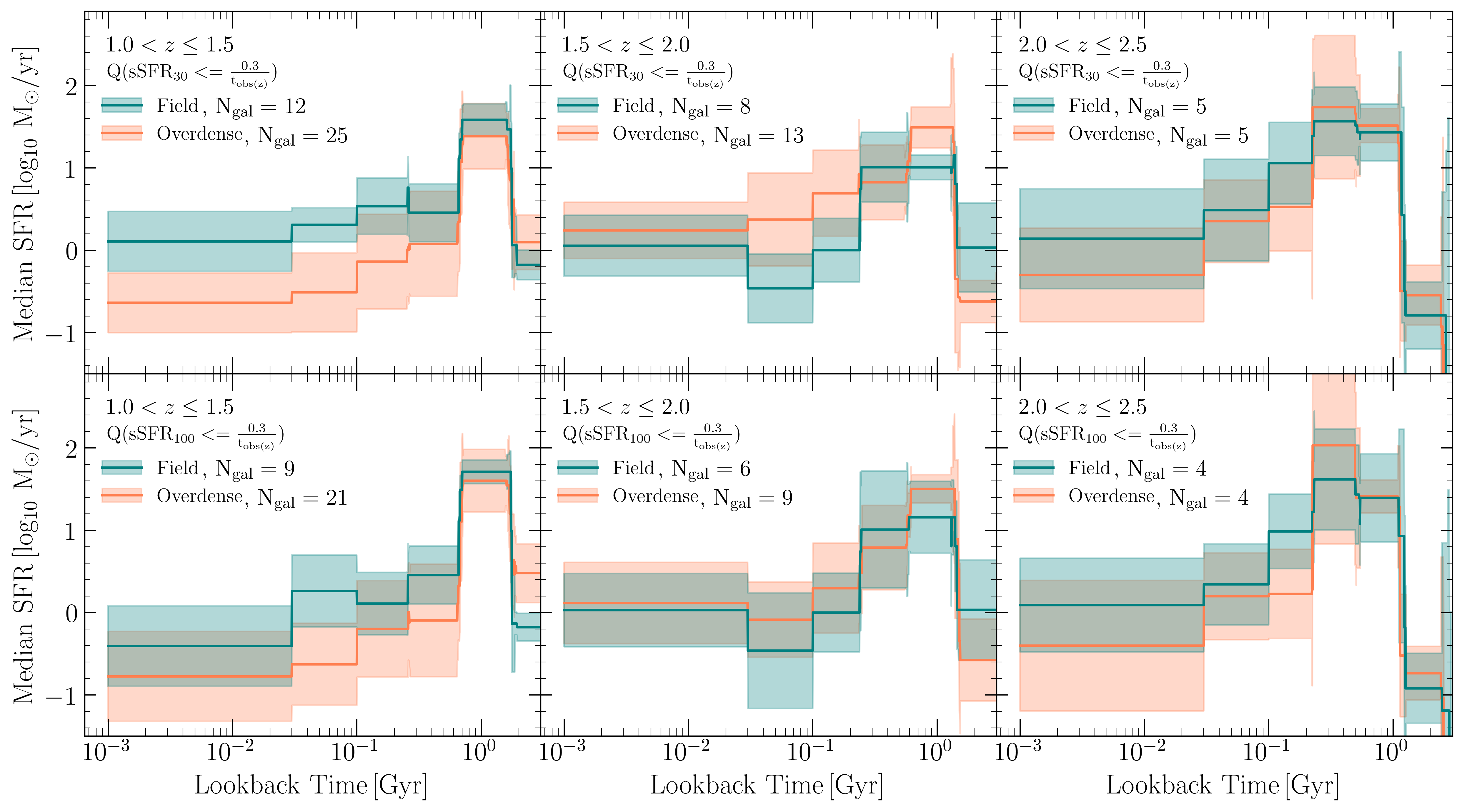}
    \caption{Representative SFHs for massive galaxies ($\rm{log_{10} M_\star/M_\odot} > 10$) that have sSFRs meeting the quenching threshold we define in Equation \ref{eq:quench_thresh}, with the top panels showing the subset defined using $\rm{sSFR_{30Myr}}$ and the bottom panels showing the corresponding populations defined with $\rm{sSFR_{100Myr}}$. The representative SFHs are determined by the stack of the individual median SFHs, with galaxies in overdensities ($\delta>3$) shown in orange and those in the field shown in blue ($|\delta| < 0.2$). The solid line represents the stacked median SFH and shaded regions indicate the spread on the median ($1.2533 \cdot \sigma/\sqrt{N}$), where $\sigma$ corresponds to the standard deviation of the individual median SFHs of a population and $N$ refers to the size of the population. At the most recent epoch ($1<z<1.5$), massive galaxies in overdensities that lie below the SFMS display a lower median SFH than that of the field over the past $\sim 300$Myr, indicating a long-lived environmental impact on their evolution.}
    \label{fig:stacked_sfh}
\end{figure*}

Using the median star-formation rates inferred within each age bin, we determine the SFHs of the quiescent candidates in overdensities and mass-matched field members. Stacking the SFHs of the respective populations within our redshift bins, in Figure \ref{fig:stacked_sfh}, we show the comprehensive median SFH representative of the typical SFH for the quiescent candidates in overdensities (orange solid line) and mass-matched field members (teal solid line), with the shaded region showing the typical spread on the median assuming Gaussian-distributed errors. We show the quenched subsets defined using $\rm{sSFR_{30Myr}}$ and $\rm{sSFR_{100Myr}}$ in the top and bottom panels respectively. Over both timescales, we observe the most distinct differences in the typical SFHs of quiescent candidates in overdensities and mass-matched field members at the lowest redshift bin $1 < z \le1.5$: the quiescent candidate population in overdensities display lower star-formation rates than mass-matched field counterparts throughout $\sim 300 \rm{Myr}$ of their history of star-formation. At distant lookback times, we note that the representative SFH of the population in overdensities shows slightly higher SFRs than those of field counterparts. These differences in the typical SFHs of the two populations possibly indicates a larger suppression of star-formation in the high-density massive quiescent candidates, likely resulting from an earlier start to their SFH and stellar mass assembly.

Toward higher redshifts ($z>1.5$), the differences in the SFHs between quiescent candidates in overdensities and mass-matched field members become increasingly minimal. Although the median representative SFH of the quiescent candidates in overdensities lies lower than the field counterparts at recent lookback times, the spread of the median SFHs between the two populations overlap substantially. 

\section{Discussion}
\label{sec:discussion}
We have shown that deviations from the SFMS increase toward lower redshift and denser local environments. Massive galaxies in overdense environments particularly exhibit lower star-formation histories relative to their field counterparts. Here, we discuss the physical processes that may drive these observed trends between star-formation and local environment.

\subsection{Environmental Influences in the Quenching Epoch}
The local environment surrounding a galaxy inherently relies on the stage of cosmic structure formation. Large-scale structure formation peaks at $1<z<2$, advancing the growth and development of massive clusters. This epoch marks the typical onset of quenching as these structures reach maturity, subjecting galaxies to processes both internal and external that can deplete their cold-gas reservoirs.

During the epochs that we probe in this work, we observe notable environmental influences on variations from the SFMS only once such mature large-scale structures have developed ($1<z<1.5$). Within this redshift range, deviations below the SFMS increase with environmental overdensity across our entire sample. These deviations are most pronounced for massive galaxies in overdense environments, which extend to lower star-formation rates than counterparts in the field. The suppression of star-formation in these high-mass galaxies in overdensities suggests the role of environmentally-induced quenching in the evolution of this population, which is broadly consistent with other observations of galaxies at similar redshifts and environments \citep[see e.g.][]{Gomez2003,Nantais2017, Tomczak2019,Lemaux2019,   Gonzalez2022, Ghaffari2026, Hewitt2025, Shieldsinprep}. Additionally, the representative star-formation history for this population of massive quiescent candidates in overdense environments remains lower throughout a substantial period in their SFH relative to that of field counterparts, indicating a long-lived environmental impact on their evolution.

A variety of physical processes can explain such observations of environmentally-induced quenching. Tidal interactions \citep[see e.g.][]{Byrd1990,Boselli, Guo2011, Yin2026} and mergers \citep[see e.g.][]{Cavaliere1992, Ellison2024, Ferreira2025} may induce morphological transformations and/or cold-gas inflows that can disrupt the typical star-formation activity. On cluster-scales, ram-pressure exerted by the surrounding medium can strip satellites of their cold gas reservoirs  \citep[see e.g.][]{Gunn1972, Ayromlou2019}. Such environmental processes subject galaxies to additional influences that result in turbulent star-formation and rapid evolution \citep{Lim2025}, which can explain the increased population of massive quiescents in overdense environments that we observe in this work.

\subsection{The Star-forming Early Universe}
At $z>2$, massive clusters and/or mature overdensities have not yet developed as the assembly of large-scale structures are still in process; however, protoclusters can be identified through measures of the environmental overdensity at these redshifts \citep[see e.g.][]{Steidel1998,Steidel2001,Li2025}.
If these $z>2$ protoclusters/overdensities serve as progenitors to the massive clusters/mature overdensities at low-redshift, we would expect to observe enhanced star-formation in high redshift overdensities to explain the rapidly quenched population at low-redshift. Trends of enhanced star-formation in high-redshift overdensities are widely observed in the literature: several confirmed overdensities at $5<z\lesssim6$ exhibit higher star-formation rates relative to counterparts in the field \citep{Helton2024, Morishita2025a} and underdense environments \citep[$\delta <0$;][]{Li2025}, indicating accelerated evolution in these high-density environments owing to cold-gas accretion. Mergers may also contribute to the SF enhancement in the early universe, as \cite{Puskas2026_mergers} show that galaxies in close pairs display moderately enhanced star-formation, particularly those situated in high-density environments.

Alternatively, local environment may have no impact on variations from the SFMS at higher redshifts; any environmental impacts may only become influential at late-times. Several works support this possibility, observing similar SFRs between galaxies in overdense environments and the field at redshifts $z>1.6$ \citep[see e.g.][]{Nantais2020}. In this case, the dense environments present at high redshift may not yet have differentiated from the field or been virialized \citep[see e.g.][]{Nantais2020}, and therefore cannot yet induce the effects that drive quenching at low-redshift overdensities. Other works show that the location within an overdensity and the scale of overdensity probed and can influence the observed properties of galaxies in overdensities, such that galaxies at the centers of extreme overdensities ($\rm{\delta \sim 100}$) as distant as $z\sim 8$ show evolved stellar populations \citep{Baker2026_z5q, Witten2026a}, resulting from earlier and rapid stellar mass assembly fostered by an earlier massive DM halo collapse and large-scale gas inflows. However, typical overdensities (such as those probed in this work) at $z\sim8$ show SFHs that are largely consistent with the SFMS and their field counterparts \citep{Witten2026b}. 

In this work, we infer only weak trends with environment above $z>3$.  As Figure \ref{fig:tail_stats} shows, at $3<z<5$ the CDF of overdensity for galaxies below the SFMS is still biased toward higher overdensities than for galaxies near the SFMS. However, at higher redshift $z>5$, it is difficult to conclude whether environmental impacts are influential at high-redshift. Generally, galaxies in overdensities and the field display similar SFHs, primarily occupying the same regions on the SFMS. We observe a slight indication that a larger fraction of galaxies lying close to the SFMS tend to reside in overdensities, possibly suggesting that galaxies in overdensities may be more likely to be in an actively star-forming phase at early epochs; however, this trend does not reach statistical significance. We note that our tracer of the star-formation history ($\rm{sSFR}$ averaged over 30 and/or 100Myr) may not be best-suited to identify enhancements in star-formation expected for high-redshift overdensities, or the environmental measure may be less reliable as the photometric redshift uncertainties increase with redshift. Such star-formation enhancements at high-redshifts typically arise from bursty episodes over short timescales \citep{McClymont2025}; hence, any potential differences in the star-formation histories of galaxies in overdensities relative to the field may be obscured over the longer timescales we analyze. Investigations of burstiness (traced by the ratio of $\rm{sSFR_{10Myr}/sSFR_{100Myr}}$) as a function of local environment in JADES find a positive trend at high redshift ($4<z<14$), such that galaxies in higher-density environments undergo increased signatures of starbursts \citep{Shieldsinprep}.
\subsection{Dependence on the Definition of Overdensity}
The measure of local environment relies on the accuracy to which the surrounding density field can be approximated. However, the impacts of projection effects and photometric redshift uncertainties are detrimental to the accuracy of environmental measures \citep[see e.g.][]{Muldrew2012}, only yielding reliable estimates at extreme overdensities. To reduce the catastrophic failures imparted by the photometric redshift uncertainties, we use an iterative computation of the local surface density contrast, sampling an incrementally different neighboring population within the typical photometric redshift uncertainty over each iteration. This method provides a distribution of local surface density contrast for every galaxy. 

In this work, we use the maximum of the surface density contrast distributions as the primary environmental measure for a galaxy. However, it is possible to leverage the density contrast distributions for each galaxy to make comprehensive use of the iterative estimates over each redshift window. We explore the impact of using the median of the window surface density estimates instead of the maximum value on recovering the true density field using the DREaM mock galaxies (see Appendix \ref{appendix:dream}). Applying the sliding window method to a sample of DREaM galaxies similar to our JADES sample, we determine the median surface density within projections of width $\Delta z = 0.2$ and compare the corresponding surface density contrast to that of the volume density contrast measured in 3D comoving space. Using the median estimate results in lower values of the surface density contrast and a narrower distribution than those determined using the maximum, indicating the increased dilution of the true overdensity measure with false proximity in projection when allowing estimates from redshift windows with a misrepresented density field to contribute significantly to the assigned surface density measure. 

Relative to the 3D volume density contrasts, Figure \ref{fig:dream_median_comp} shows that using the median surface density estimate has a weaker correlation than the maximum estimate (shown in Figure \ref{fig:dream_density_contrast_comp}). Additionally, the catastrophic failure rate increases when using the median surface density estimate at high true overdensities, as indicated by the horizontal branch in the distributions that displays the spurious identification of very high 3D overdensities as field environments. These features motivate our adoption of the maximum of the surface density contrast distributions as the primary environmental measure in this work; nevertheless, we confirm that the environmental trends we observe with star-formation remain qualitatively similar when using an adjacent measure, albeit slightly weaker.

\section{Conclusions}
\label{sec:conclusions}
In this work, we have explored the connections between local galaxy environment and star-formation within JADES between $1<z\le8$. We estimate the local surface density for galaxies within our sample using projected distances to the fifth nearest-neighbor and define the density contrast $\delta$ as a proxy for local galaxy environment. Using the inferred physical properties provided as part of JADES DR5, we have investigated how local galaxy environment impacts the history of star-formation and mass assembly across cosmic time.

At intermediate-to-high redshifts ($5<z\le8$), galaxies in our sample primarily lie on the SFMS, with galaxies in overdensities and the field occupying similar locations within the $\rm{sSFR_{100Myr}}-M_\star$ plane. We therefore do not observe strong correlations between the local environmental overdensity and deviations from the SFMS. However, we observe a slight indication that a larger fraction of galaxies beyond $z>5$ that lie close to the SFMS tend to reside in overdense environments, which may suggest that the local environment can shape how early star-formation begins in galaxies.  

Leading up to the peak of cosmic star-formation (at $z<5$), offsets from the SFMS become more prominent, revealing moderate trends between deviations below the SFMS and local environment. At these redshifts, deviations below the SFMS become increasingly common toward higher overdensities. We have shown that the distributions of local environments of galaxies lying close to the SFMS differ significantly from those residing well-below the SFMS, such that the environments of galaxies below the SFMS exhibit a larger tail toward high overdensity.

Not only are deviations below the SFMS more common at high overdensities, but we also observe that the extent of these deviations are larger than that of the field for the lowest redshifts in our sample ($1<z<1.5$). Within the SFMS plane, the $\rm{sSFR_{100Myr}-M_\star}$ distributions of galaxies in overdensities extend lower than that of the field at the high-mass end, indicating both an increased occurrence and larger magnitude of deviations below the SFMS. Stacking the median SFHs of the subset of massive galaxies in overdensities lying well-below the SFMS highlights that the suppression of star-formation within this population relative to the typical SFH of galaxies in the field persists throughout the past $\sim$300Myr of star-formation. 

These observations suggest that the local environmental overdensity can drive the rapid evolution of galaxies, particularly those that are massive. We note that such environmental influences may be influential as far as $z\sim5$, but are more prominent following the decline in cosmic star-formation ($z<1.5$). 

While this work shows connections between environment and star-formation, the environmental measure we use relies on projected estimates of the local surface density, which provides a limited representation of the true overdensity. To fully uncover the role of local galaxy environment on their evolution, large spectroscopic samples across wide areas and over considerable depth remain necessary. The future for such analyses is bright, with surveys such as the $\textit{Nancy Grace Roman Space Telescope}$ High Latitude Wide Area Survey \citep[][]{Akerson2019} and $\textit{Rubin/LSST}$ currently underway \citep{Ivezic2019}.

\begin{acknowledgments}
We thank \cite{Shieldsinprep} for helpful coordination of paper timelines, and William M. Baker for insightful conversations. BER acknowledges support as a Distinguished Visitor at the Institute of Astronomy at the University of Cambridge.
We acknowledge the JWST/NIRCam contract to the University of Arizona, NAS5-02105,  and JWST Programs 3215, 5015 and 10790.
QD acknowledges support from a PhD studentship awarded by Trinity College, University of Cambridge.
AU acknowledges support by the National Science Foundation Graduate Research Fellowship Program under Grant No. 2240310. Any opinions, findings, and conclusions or recommendations expressed in this material are those of the author(s) and do not necessarily reflect the views of the National Science Foundation.
ST acknowledges support by the Royal Society Research Grant G125142.
AJB acknowledges funding from the "FirstGalaxies" Advanced Grant from the European Research Council (ERC) under the European Union’s Horizon 2020 research and innovation programme (Grant agreement No. 789056).
PR acknowledges support from the University of Texas at Austin Cosmic Frontier Center. 
The research of CCW is supported by NOIRLab, which is managed by the Association of Universities for Research in Astronomy (AURA) under a cooperative agreement with the National Science Foundation. CNAW acknowledges support from the JWST/NIRCam contract to the University of Arizona NAS5-02105.

The authors acknowledge use of the lux supercomputer at UC Santa Cruz, funded by NSF MRI grant AST 1828315.

This work is based on observations made with the NASA/ESA/CSA James Webb Space Telescope. The data were obtained from the Mikulski Archive for Space Telescopes at the Space Telescope Science Institute, which is operated by the Association of Universities for Research in Astronomy, Inc., under NASA contract NAS 5-03127 for JWST.

JADES DR5 includes NIRCam data from JWST programs 1176, 1180, 1181, 1210, 1264, 1283, 1286, 1287, 1895, 1963, 2079, 2198, 2514, 2516, 2674, 3215, 3577, 3990, 4540, 4762, 5398, 5997, 6434, 6511, and 6541.

JADES DR5 includes MIRI data from JWST programs 1180, 1181, and 1207.

The authors acknowledge the teams of programs 1895, 1963, 2079, 2514, 3215, 3577, 3990, 6434, and 6541 for developing their observing program with a zero-exclusive-access period.
\end{acknowledgments}

AI was not used for the analysis, ideas, or text presented in this paper.

\facilities{JWST(NIRCam and MIRI) and HST(ACS)}
\software{Astropy \citep{astropy1, astropy2, astropy3},
NumPy \citep{numpy}, scipy \citep{scipy},  matplotlib \citep{matplotlib}, seaborn \citep{seaborn}, Prospector \citep{Johnson2021}, SEDPY \citep{sedpy}, FSPS \citep{fsps}, nautilus \citep{nautilus}, emcee \citep{emcee}, h5py \citep{h5py, hdf5_book}.}

\appendix{}
\renewcommand\thefigure{\thesection\arabic{figure}} 
\section{Accuracy of Projected Environmental Measures}
\setcounter{figure}{0}
\label{appendix:dream}

Performing the environmental measurement in projections is necessary due to the broad uncertainty on the photometric redshifts, but also reduces the accuracy of tracing the large-scale structure. In this Appendix, we explore how our projected estimates of the local environment compare to the true 3D structure using mock galaxies from DREaM \citep{Drakos2022}. As these synthetic galaxy catalogs are sourced from lightcones constructed from dark matter simulations, they provide realistic local galaxy environments for the simulated $\rm{1 deg^2}$ area across a broad range of cosmic time (up to $z\sim12$) and can serve as a testbed to analyze the impacts of projections on our environmental measure.

\begin{figure*}
    \centering
    \includegraphics[width=\linewidth]{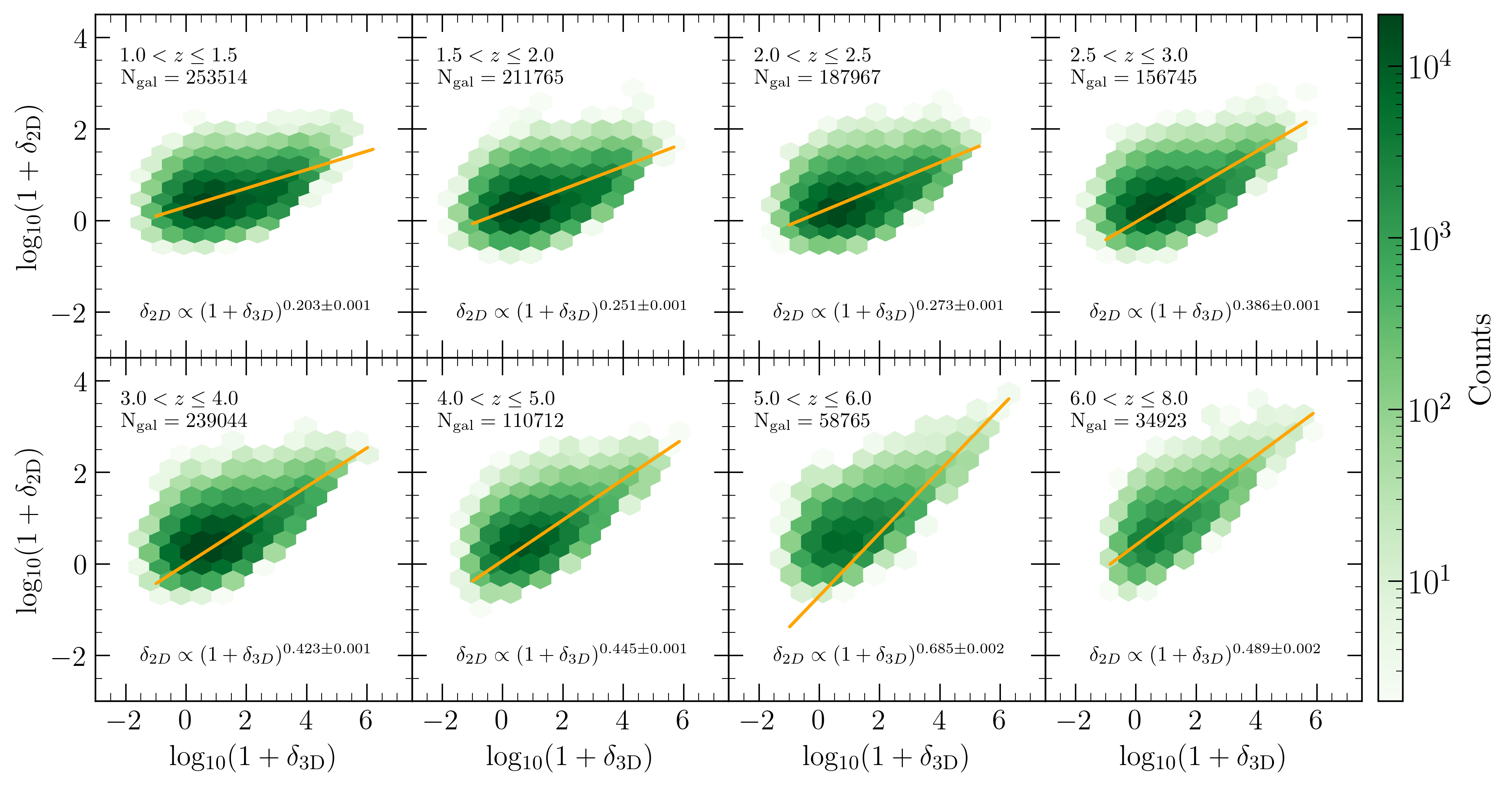}
    \caption{Comparison of the maximum surface density contrasts computed with the sliding window method described in this work, taking projected planes of width $\Delta z = 0.2$ ($\delta_{2D}$; y-axis), to the volume density contrasts computed in 3-dimensional space $\delta_{3D}$, using the comoving line-of-sight distance as an additional axis for determining local proximity to neighboring galaxies. The green points represent the number of galaxies within a hexagonal bin, with darker colors representing a larger number. The orange line represents the fitted power law parametrization, with the best-fit slope reported in each panel; we note that there are particularly large overdensities between $5<z\le6$ that skew the fit from the bulk of the distribution at underdensities. The projected measure of the density contrast $\delta_{2D}$ shows greater agreement with the volume density contrast $\delta_{3D}$ with increasing redshift and toward larger true overdensities (as $\delta_{3D}$ increases). }
    \label{fig:dream_density_contrast_comp}
\end{figure*}

We start by selecting a sample of galaxies within the DREaM catalogs with similar criteria to that of our JADES sample: we choose mock galaxies between $1<z\le8$ and with a threshold flux at F444W greater than 15nJy . Dividing this sample into redshift slices of width $\Delta z=0.2$, we
investigate the extent to which two-dimensional overdensities reflect three-dimensional overdensities. We apply our sliding redshift window measurement that offers greater flexibility in the identification of nearest-neighbors described in Section \ref{sec:sliding_window} that we devise to account for photometric redshift uncertainties. Applying this measurement to our DREaM sample, we obtain estimates of the local surface density contrast ($\rm{\delta_{2D}}$) and compare these to the corresponding local volume density contrast computed in 3D comoving space. In Figure \ref{fig:dream_density_contrast_comp}, we show the redshift evolution of the relationship between these measures of the local environment. In field/low-density environments ($\delta_{3D} <0$) and at low redshifts ($z<3$), the projected estimates of the local surface density contrast show substantial scatter relative to the 3D volume densities. Toward high-density environments and high-redshift, the projected local environment better traces the 3D environment. While the 2D density contrasts do not follow a direct 1-1 correspondence with those measured in 3D, high overdensities identified within 2D projections are reliably reflected as large 3D overdensities. We therefore note that even with the sliding window measurement, estimates of the local environment made using projections may only be reliable in extreme overdensities, motivating our selection of a high-overdensity threshold ($\delta>3$) throughout this work.

\begin{figure*}
    \centering
    \includegraphics[width=\linewidth]{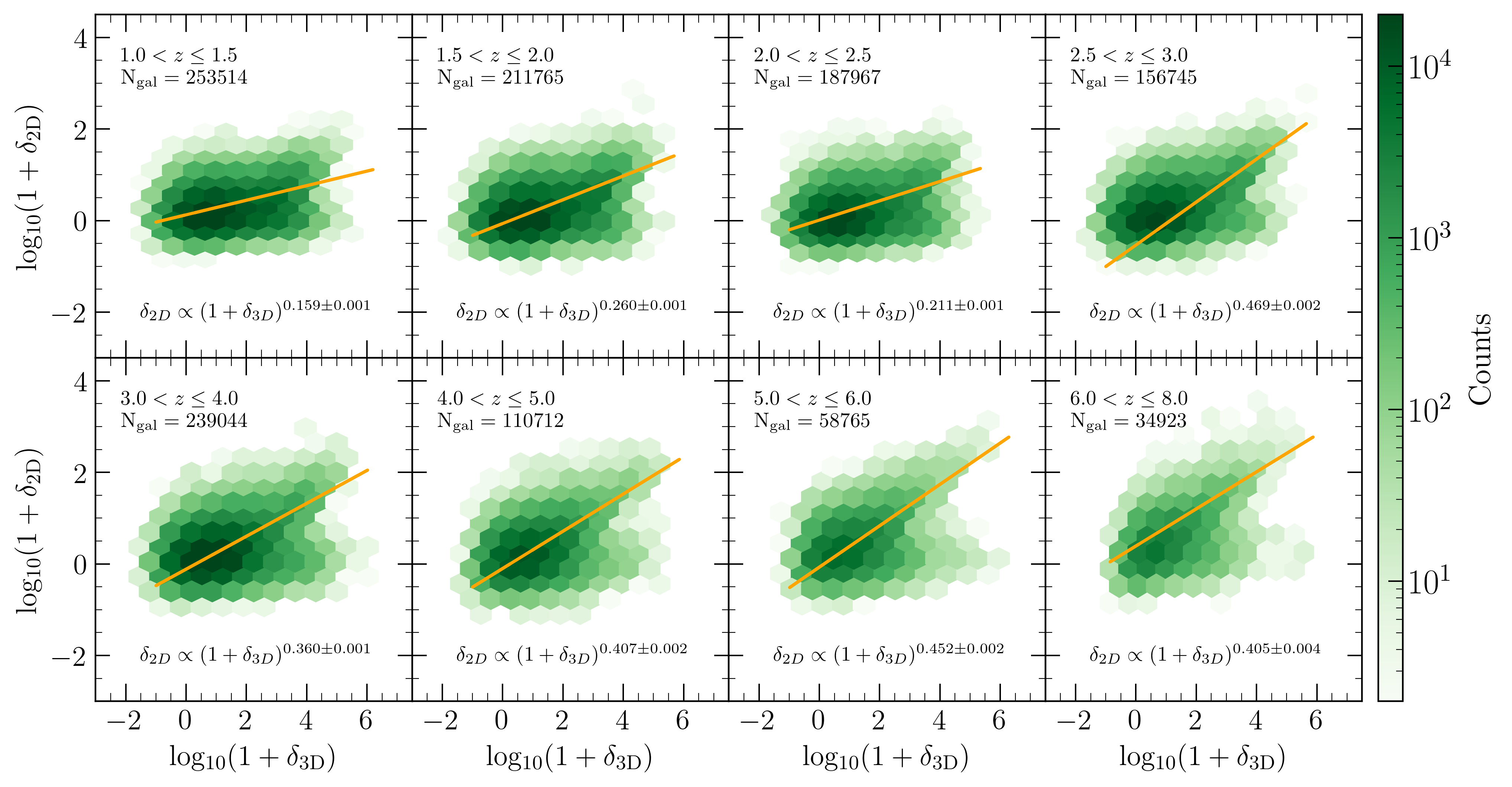}
    \caption{Comparison of the median surface density contrasts computed with the sliding window method described in this work, within projections of width $\Delta z = 0.2$ ($\delta_{2D}$; y-axis), to the volume density contrasts computed in 3-dimensional space $\delta_{3D}$, using the comoving line-of-sight distance as an additional axis for determining local proximity to neighboring galaxies. The green points represent the number of galaxies within a hexagonal bin, with darker colors representing a larger number. The orange line represents the fitted power law parametrization, with the best-fit slope reported in each panel.}
    \label{fig:dream_median_comp}
\end{figure*}

As an alternative to using the maximum of the surface densities computed within the sliding window measurements, we test the performance of using the median surface density in our DREaM sample. Applying the same sliding window method and taking the median of the window surface density estimates, we compare the recovery of the projected median surface density contrast measure relative to the volume density contrast in Figure \ref{fig:dream_median_comp}. We find that using the median of the window surface densities dilutes the true overdensity measure such that the catastrophic failure rate increases considerably, with many extreme high 3D overdensities wrongly assigned to the field population with the projected median measure. Furthermore, we note that the correlations between $\delta_{2D}$ and $\delta_{3D}$ decrease when using the median surface density estimates, as the best-fit slopes reported in Figure \ref{fig:dream_median_comp} are lower than those of Figure \ref{fig:dream_density_contrast_comp} across all redshifts.

\renewcommand\thefigure{\thesection\arabic{figure}} 

\section{Impact of Varying Overdensity Threshold}
\setcounter{figure}{0}
\label{appendix:overdensity_threshold}
Using projected measures of the environmental overdensity may only be reliable in extreme overdensities. In this work, we therefore aim to explore properties primarily in high-overdensities. For the subset of overdensities we define, we choose an overdensity threshold of 3, as this value roughly corresponds to the 90th percentile of the density contrast distributions across our redshift range.

\begin{figure*}
    \centering
    \includegraphics[width=\linewidth]{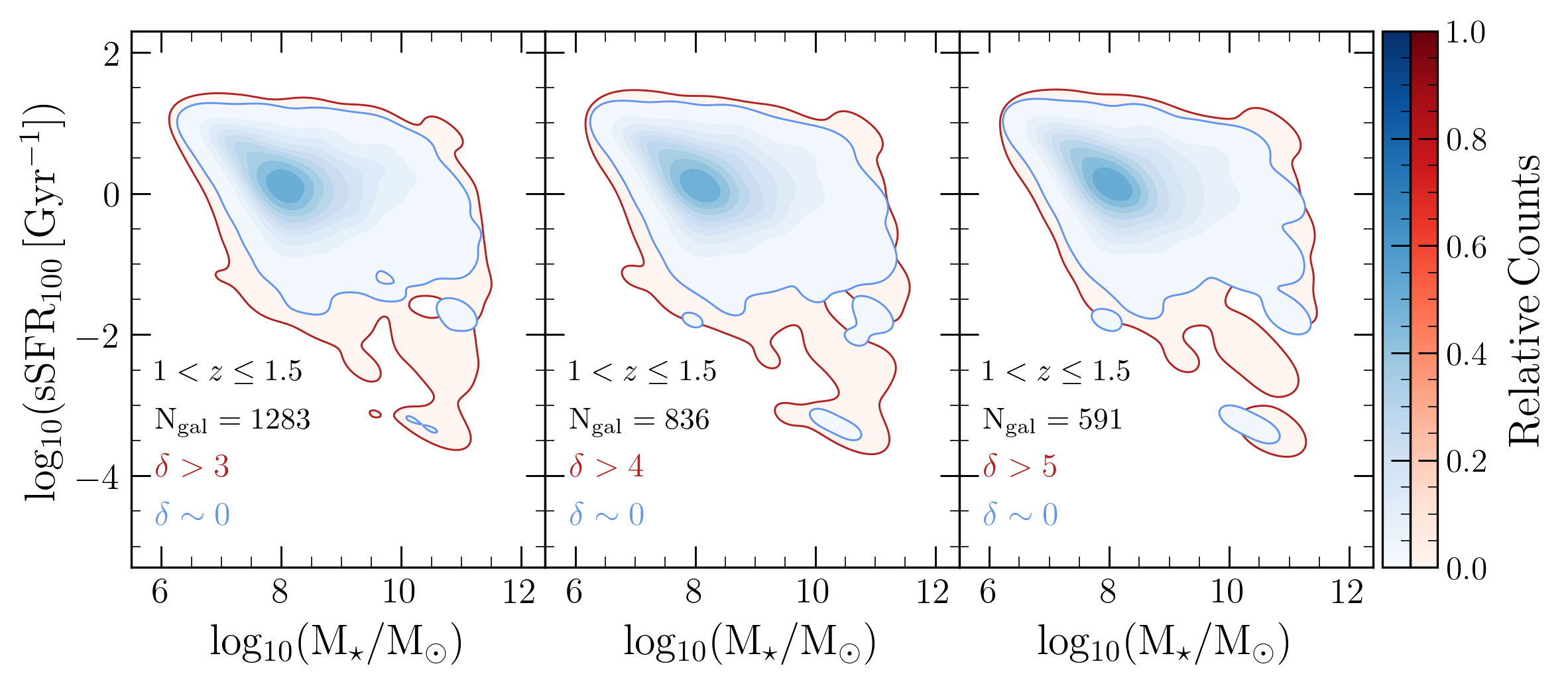}
    \caption{Demonstration of variation in observed trends between deviations below the SFMS and environmental overdensity for different selections of the overdensity threshold $\delta$. Within each panel, we show contours of the KDE joint $\rm{sSFR_{100Myr}}-M_\star$ distributions for galaxies in overdensities (red) and the field (blue). Panels are ordered left-to-right according to increasing overdensity thresholds, defining overdensities as those with $\delta >3, 4, \rm{and} \, 5$ in the left, central, and rightmost panels respectively}
    \label{fig:varying_overdensity_threshold}
\end{figure*}

We show here how the observed trends of deviations below the SFMS in local overdensities relative to the field may vary had we chosen higher density contrasts as the threshold for defining overdensities. In Figure \ref{fig:varying_overdensity_threshold}, we show contours of the KDE joint $\rm{sSFR_{100Myr}}$ and stellar mass distributions for galaxies in overdensities (red) and in the field (blue) between $1<z<1.5$, with each panel showing a different overdensity threshold ($\delta> 3, 4, \rm{and} \, 5$ in the left, central, and rightmost panels respectively). We note that we choose an equal number of galaxies in both subsets, taking a random selection of the larger population of size equal to the minimum of the sample sizes. The trend of larger deviations below the SFMS for galaxies in overdensities relative to those in the field persists across different overdensity thresholds; however, the shape of the contours vary according to the shrinking number of galaxies with increasing overdensity threshold.  

\bibliography{ref}{}
\bibliographystyle{aasjournalv7}

\end{document}